\documentclass[journal,twoside,web]{ieeecolor}
\usepackage{generic}
\usepackage{cite}
\usepackage{amsmath,amssymb,amsfonts}
\usepackage{graphicx}
\usepackage{stfloats}
\usepackage{booktabs,array,makecell,multirow}
\usepackage{textcomp}

\usepackage{url}
\usepackage{hyperref}
\usepackage{etoolbox}
\makeatletter\patchcmd{\ps@titlepagestyle}{\includegraphics[scale=.65]{\logoname.eps}}{}{}{}\patchcmd{\ps@titlepagestyle}{\includegraphics[width=\logowidth]{\logoname.eps}}{}{}{}\patchcmd{\ps@titlepagestyle}{\includegraphics[width=\logowidth]{\logoname.eps}}{}{}{}\patchcmd{\ps@titlepagestyle}{\includegraphics[width=\logowidth]{\logoname.eps}}{}{}{}\makeatother
\patchcmd{\thebibliography}{\section*{\color{black}}}{\section*{References}}{}{}
\hypersetup{hidelinks}

\begin{document}
\title{Iteration- and Coordinate-Adaptive Feature Modulation for Zero-Shot Self-Supervised Accelerated MRI Reconstruction}
\author{Namgyu Han, Sunju Kim, Tae Hyung Kim, and Jaejin Cho
\thanks{This work was supported by the National Research Foundation of Korea (NRF) grants funded by the Korean government (MSIT) under Grant RS-2025-00555277 and Grant RS-2026-25601086. \textit{(Corresponding authors: Jaejin Cho and Tae Hyung Kim.)}}
\thanks{Namgyu Han, Sunju Kim, and Jaejin Cho are with the Department of Artificial Intelligence and Robotics, Sejong University, Seoul 05006, South Korea (e-mail: namgyu059@sju.ac.kr; rinoqwer@sju.ac.kr; jaejincho@sejong.ac.kr).}
\thanks{Tae Hyung Kim is with the Department of Computer Engineering, Hongik University, Seoul 04066, South Korea (e-mail: taehyung@hongik.ac.kr).}}
\maketitle
\begin{abstract}
Accelerated magnetic resonance imaging shortens acquisition by sampling k-space below the Nyquist rate, making reconstruction an ill-posed inverse problem. Scan-specific self-supervised methods recover images from a single undersampled acquisition without relying on fully sampled ground-truth datasets. To prevent severe overfitting to the limited data, existing frameworks commonly adopt compact convolutional neural network backbones whose parameters are shared across unrolled reconstruction iterations. However, standard convolution applies spatially invariant filtering, and weight sharing enforces identical denoising at every unrolled iteration, ignoring both the spatial heterogeneity of coil-geometry noise amplification and the progressive evolution of image quality over iterations. We propose a feature modulation framework in which a compact coordinate- and iteration-conditioned multilayer perceptron generates spatially varying, channel-wise affine gain and bias fields that transform intermediate representations within the shared convolutional neural network backbone. Initialized to identity and optimized end-to-end with the network under a self-supervised objective, the modulation introduces a modest parameter overhead. Evaluations across fastMRI knee, magnetization-prepared rapid gradient-echo, and diffusion-weighted acquisitions show that the proposed framework outperforms representative scan-specific baselines in quantitative image quality. Ablation studies show that each conditioning input contributes individually and that their combination performs more consistently. On the diffusion-weighted data lacking ground-truth references, the proposed framework improves the split-half reproducibility of estimated fiber orientations while preserving repeat-consistent fine detail. 
\end{abstract}

\begin{IEEEkeywords}
Accelerated magnetic resonance imaging, implicit neural representation, network feature modulation, scan-specific self-supervised learning, unrolled optimization.
\end{IEEEkeywords}

\section{Introduction}
\IEEEPARstart{M}{agnetic} resonance imaging (MRI) provides excellent soft-tissue contrast without ionizing radiation, making it essential for neurological, musculoskeletal, and cardiovascular diagnostics. However, its inherently slow data acquisition limits clinical throughput, increases patient discomfort, and raises susceptibility to motion artifacts. MRI data are acquired in k-space, the spatial Fourier domain of the image. Accelerated MRI shortens the scan by sampling k-space below the Nyquist rate, which turns reconstruction into an ill-posed inverse problem.

Parallel imaging methods such as sensitivity encoding (SENSE)~\cite{ref01} and generalized autocalibrating partially parallel acquisitions (GRAPPA)~\cite{ref02} exploit the spatially varying sensitivities of multi-channel receiver coils to recover images from undersampled k-space, and they remain widely used in clinical practice at moderate acceleration. At higher acceleration factors, however, their performance degrades due to amplified noise and residual aliasing. Model-based reconstruction mitigates this degradation by imposing hand-crafted priors, including sparsity in transform domains~\cite{ref03} and structured low-rankness in k-space, as in low-rank modeling of local k-space neighborhoods (LORAKS)~\cite{ref04}. Such priors require careful hyperparameter tuning and can over-smooth fine structure under aggressive undersampling.

Deep learning has further improved reconstruction quality, most prominently through unrolled networks such as variational networks~\cite{ref05} and model-based deep learning (MoDL)~\cite{ref06}, which learn image priors from large collections of fully sampled reference data. In practice, such references are often unavailable or impractical to acquire. Fully sampled acquisition is prohibitively long for motion-sensitive or diffusion-weighted protocols, and a model trained on one anatomy, contrast, or sampling pattern may degrade on another.

These limitations have motivated zero-shot, scan-specific approaches that optimize a network from scratch using only the measurements of the scan being reconstructed. Deep image prior (DIP)~\cite{ref07} showed that an untrained convolutional architecture can itself regularize an ill-posed recovery. In MRI, self-supervised learning via data undersampling (SSDU)~\cite{ref08} withholds a subset of the acquired k-space samples and uses them as training targets, and zero-shot self-supervised learning (ZS-SSL)~\cite{ref09} extends this strategy to the single-scan setting. Implicit neural representations offer an alternative scan-specific route, as in implicit neural representation learning with prior embedding (NeRP)~\cite{ref10} and implicit representation for joint coil sensitivity and image estimation (IMJENSE)~\cite{ref11}. Collectively, these methods approach supervised reconstruction quality without any external training data, and they can therefore be applied directly to new sequences, anatomies, and scanners.

Because a single scan provides limited training data, scan-specific methods typically rely on compact convolutional neural network (CNN) denoisers embedded in a physics-based unrolled network, with weights shared across the unrolled iterations to control model complexity. This design, however, is invariant along two axes on which the reconstruction problem itself varies. Spatially, convolution applies the same filters at every location, although aliasing and coil-dependent noise amplification are strongly position-dependent. Across iterations, weight sharing applies the same denoising operation at every stage, although the artifact level and image statistics evolve as the reconstruction progresses. Both invariances constrain what a weight-shared network can express, and enlarging the CNN is not a remedy because the single-scan regime cannot support additional capacity without overfitting.

In this work, we propose GUIDE (Guiding Unrolled networks with Implicit Dynamic Embeddings), a feature modulation framework that addresses both invariances with a single mechanism. A compact multilayer perceptron (MLP) conditioned on spatial coordinates and the unrolled iteration index generates spatially varying, channel-wise gain and bias fields, and these fields transform the intermediate features of the shared CNN denoiser. Feature-wise modulation of this form originates in supervised computer vision~\cite{ref12}, but it has not been explored for scan-specific MRI reconstruction, where no external conditioning signal exists. The modulation is initialized to the identity, introduces a modest parameter overhead, and is optimized jointly with the reconstruction under the standard self-supervised objective. We evaluate GUIDE on in-vivo knee (fastMRI), brain magnetization-prepared rapid gradient-echo (MPRAGE), and diffusion-weighted acquisitions, where it outperforms representative scan-specific baselines in quantitative image quality. Ablation studies show that both inputs contribute individually and that the combined configuration is the most consistent. For the diffusion-weighted acquisitions, which lack fully sampled references, we therefore assess reconstruction through the split-half reproducibility of fiber-orientation estimates together with a repeat-based index of preserved detail. Under both criteria, GUIDE outperforms the unmodulated baseline.

\section{Related Work}

\subsection{MRI Signal Model and Parallel Imaging}
In multi-coil MRI, the acquired measurements follow a linear signal model written as

\begin{equation}
\mathbf{y}_j = \mathcal{P}_{\Omega}\mathcal{F}\mathbf{S}_j\mathbf{x} + \boldsymbol{\epsilon}_j,
\label{eq:p17}
\end{equation}

\noindent where \(\mathbf{x}\) is the underlying image, \(\mathbf{S}_j\) is the spatial sensitivity operator of coil \(j\), \(\mathcal{F}\) is the Fourier transform, \(\mathcal{P}_{\Omega}\) selects the acquired k-space locations indexed by \(\Omega\), and \(\boldsymbol{\epsilon}_j\) denotes measurement noise.

Accelerated MRI reconstruction is the inverse problem of estimating \(\mathbf{x}\) from these incomplete measurements while preserving agreement with the acquired samples. Each coil observes the same anatomy through a different sensitivity profile, and parallel imaging exploits this redundancy to compensate for missing measurements. SENSE~\cite{ref01} separates aliased image signals using explicit coil sensitivity maps, whereas GRAPPA~\cite{ref02} interpolates missing k-space samples from neighboring measurements across coils. Autocalibrated methods commonly retain a fully sampled central k-space region, referred to as the autocalibration signal (ACS) region, from which interpolation kernels or coil sensitivities are estimated, as developed in eigenvector-based iterative self-consistent parallel imaging reconstruction (ESPIRiT)~\cite{ref13}. The ability to separate overlapping signals depends on the local coil configuration, so noise amplification varies across the image even within a single scan~\cite{ref01}. This spatial heterogeneity motivates image priors that can adapt their processing to local structure and signal quality.

\subsection{Unrolled Reconstruction Networks}
Classical regularized reconstruction augments data consistency with explicit assumptions about image structure. Compressed sensing exploits sparsity in wavelet or finite-difference domains~\cite{ref03}, and structured low-rank methods such as LORAKS~\cite{ref04} promote low-rank structure in matrices built from local k-space neighborhoods, with SENSE-LORAKS~\cite{ref14} combining this regularization with sensitivity encoding. Unrolled networks replace such hand-crafted priors with learned components by mapping the steps of an iterative algorithm onto a finite sequence of network stages. The variational network~\cite{ref05} learns regularization filters and update parameters within an unrolled gradient scheme. MoDL~\cite{ref06} formulates reconstruction with a CNN denoiser \(D_{\theta}\) as

\begin{equation}
\widehat{\mathbf{x}}=\underset{\mathbf{x}}{\arg\min}\,\bigl\{\|\mathbf{A}\mathbf{x}-\mathbf{y}\|_2^2+\lambda\|\mathbf{x}-D_{\theta}(\mathbf{x})\|_2^2\bigr\}, \label{eq:p22}
\end{equation}

\noindent where \(\mathbf{A}\) combines coil sensitivities, Fourier encoding, and sampling, and \(\mathbf{y}\) collects the multi-coil measurements. Its stages alternate denoising with a quadratic data-consistency update

\begin{equation}
\thickmuskip=3mu\relax \mathbf{z}^{(i)}=D_{\theta}(\mathbf{x}^{(i)}),\,\mathbf{x}^{(i+1)}=(\mathbf{A}^{H}\mathbf{A}+\lambda\mathbf{I})^{-1}(\mathbf{A}^{H}\mathbf{y}+\lambda\mathbf{z}^{(i)}), \label{eq:p24}
\end{equation}

\noindent where the stage index \(i\) counts unrolled iterations within one network evaluation rather than training epochs. Conjugate gradients implement the update without forming the inverse explicitly. MoDL shares the denoiser parameters across all stages, which reduces model complexity and is particularly attractive when training data are limited.

\subsection{Scan-Specific Self-Supervised Reconstruction With Convolutional Networks}
The original unrolled formulations learn their parameters from fully sampled reference images. However, such references are often unobtainable in practice, owing to limited scan time, subject motion during acquisition, and geometric distortion mismatch in echo-planar imaging (EPI). Self-supervised alternatives therefore remove the requirement of fully sampled references. Noise2Noise~\cite{ref15} learns from pairs of independently corrupted observations, and Noise2Void~\cite{ref16} predicts masked pixels under the assumption of pixelwise independent noise. In MRI, the known forward model enables supervision directly in the measurement domain. SSDU~\cite{ref08} withholds a subset of the acquired k-space locations from data consistency and uses the withheld measurements as training targets, so the loss targets are acquired samples rather than samples that were never measured. The original SSDU is self-supervised in how its training signal is obtained, yet it still trains across a dataset of undersampled scans. ZS-SSL~\cite{ref09} makes the approach scan-specific as well, optimizing the network on the target scan alone by partitioning its acquired sampling set into mutually disjoint subsets as

\begin{equation}
\Omega = \Omega_{\mathrm{trn}} \sqcup \Omega_{\mathrm{loss}} \sqcup \Omega_{\mathrm{val}},
\label{eq:p29}
\end{equation}

\noindent where \(\Omega_{\mathrm{trn}}\) supplies data consistency, \(\Omega_{\mathrm{loss}}\) supplies the training loss, and \(\Omega_{\mathrm{val}}\) is excluded from gradient-based training. The network reconstructs an image \(\widehat{\mathbf{x}}_{\theta,\Omega_{\mathrm{trn}}}\) with parameters \(\theta\), where the second subscript denotes the sampling set supplied to the data-consistency updates, and the parameters are updated with a normalized loss combining unsquared norms,

\begin{equation}
\mathcal{L}(\theta)=\frac{1}{2}\sum_{p=1}^{2}\frac{\|\mathbf{A}_{\Omega_{\mathrm{loss}}}\widehat{\mathbf{x}}_{\theta,\Omega_{\mathrm{trn}}}-\mathbf{y}_{\Omega_{\mathrm{loss}}}\|_p}{\|\mathbf{y}_{\Omega_{\mathrm{loss}}}\|_p},
\label{eq:p31}
\end{equation}

\noindent where the subscript \(\Omega_{\mathrm{loss}}\) restricts the forward operator and the measurements to the withheld locations.  For validation, the image is reconstructed as \(\widehat{\mathbf{x}}_{\theta,\Omega_{\mathrm{trn}}\cup\Omega_{\mathrm{loss}}}\) and the same normalized loss is evaluated against \(\mathbf{y}_{\Omega_{\mathrm{val}}}\), which monitors overfitting and determines the early stopping point. After training, the final image is reconstructed as \(\widehat{\mathbf{x}}_{\theta,\Omega}\) using all acquired measurements. GUIDE adopts this scan-specific setting, and the unmodulated ZS-SSL network serves as its baseline.

\subsection{Implicit Neural Representations and Feature Modulation}
Implicit neural representations (INRs) parameterize a signal as a continuous function of spatial coordinates, typically through an MLP equipped with sinusoidal activations as in sinusoidal representation networks (SIREN)~\cite{ref17} or with positional encodings such as random Fourier features~\cite{ref18} and multiresolution hash encodings~\cite{ref19}. In medical imaging, such representations have been applied to reconstruct individual scans. NeRP~\cite{ref10} embeds a prior image of the same subject into a coordinate-based representation and adapts it to sparse measurements of the target scan, so it is optimized per scan but presupposes an earlier reference image. IMJENSE~\cite{ref11} is strictly scan-specific, jointly estimating the image and polynomial coil sensitivity maps (CSM) from the undersampled k-space of the target scan without any external information. These approaches replace the local neighborhood prior of convolution with the implicit smoothness prior of a coordinate MLP, whose strength is governed by the encoding bandwidth. CoordConv~\cite{ref20} instead injects position into a CNN by concatenating coordinate channels to its input, although the appended coordinates are then processed by the same spatially invariant filters.

A complementary line of work adjusts CNN activations through feature modulation. Feature-wise linear modulation (FiLM)~\cite{ref12} generates channel-wise gain and bias from a conditioning input such as a question embedding, applying the same coefficients at every spatial location. Spatially-adaptive denormalization (SPADE)~\cite{ref21} makes the coefficients spatially varying but derives them from an external semantic segmentation mask, and CoordGate~\cite{ref22} applies a coordinate-driven multiplicative gate to convolutional outputs in supervised restoration settings. These mechanisms were all developed for settings in which an external conditioning signal or a supervised objective is available. GUIDE instead uses an INR to represent the modulation fields rather than the image, generating spatially varying, channel-wise gain and bias from spatial coordinates and the unrolled iteration index alone, and lets the self-supervised reconstruction objective shape the modulation. The CNN retains its neighborhood prior, while the jointly optimized MLP controls how features are processed at each location and reconstruction stage.

\section{Method}

\subsection{Overview of the Proposed GUIDE Framework}
The scan-specific setting favors compact CNN backbones with parameters shared across the unrolled stages, and the resulting spatial and stage invariances limit how the denoiser can respond to position-dependent artifacts and stage-dependent image statistics. GUIDE removes both invariances by modulating the intermediate features of the shared CNN, while leaving the backbone, the data-consistency structure, and the self-supervised objective unchanged.

\begin{figure*}[!t]
\centering
\includegraphics[width=\textwidth,height=0.72\textheight,keepaspectratio]{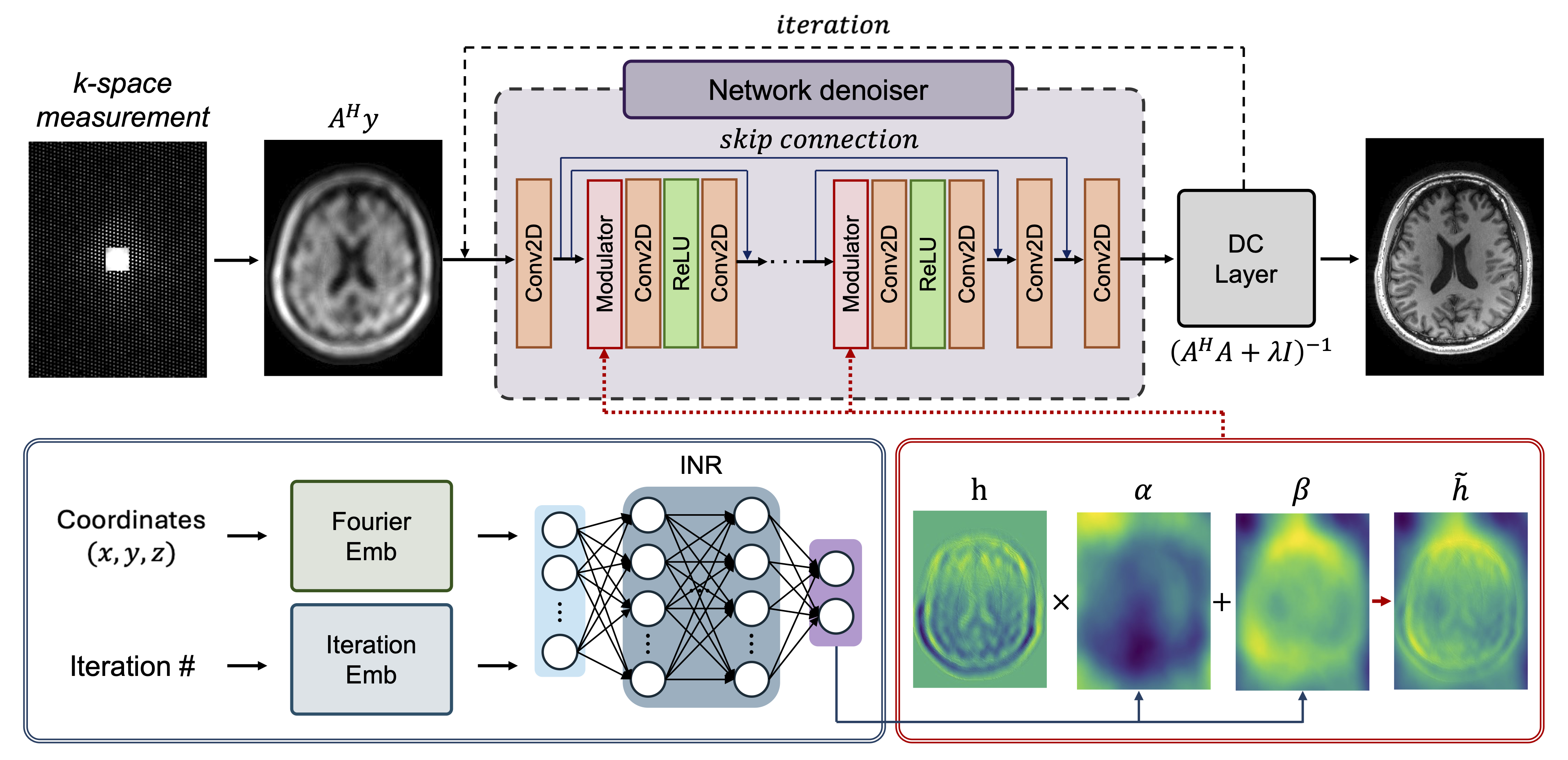}
\caption{Overview of GUIDE. (a) The image-domain unrolled network alternates a weight-shared residual CNN denoiser with conjugate-gradient data consistency. (b) The INR-based generator combines fixed Fourier-encoded spatial coordinates with a learned iteration embedding to generate channel-wise gain and bias fields through a shared MLP. (c) Element-wise modulation of a representative feature channel, with \(h\), \(\alpha\), \(\beta\), and \(\widetilde{h}\) denoting the input feature map, gain field, bias field, and modulated feature map, respectively. The generated fields are applied before the first convolution of each residual module and shared across modules within each iteration. The modulation is initialized to the identity and optimized jointly with the network under the scan-specific self-supervised objective.}
\label{fig:1}
\end{figure*}

Fig.~\ref{fig:1} illustrates the unrolled reconstruction network, the INR-based modulation generator, and the feature modulation operation. Fig.~\ref{fig:1}(a) shows the image-domain unrolled network, which starts from the adjoint reconstruction of the acquired k-space and alternates a residual CNN denoiser with conjugate-gradient data consistency. Fig.~\ref{fig:1}(b) shows the modulation generator, which combines fixed Fourier-encoded spatial coordinates with a learned iteration embedding to generate channel-wise gain and bias fields through a shared MLP. Fig.~\ref{fig:1}(c) illustrates the element-wise application of these fields to a representative feature channel, transforming \(h\) into \(\widetilde{h}\) through gain \(\alpha\) and bias \(\beta\). The same fields are applied at the input to every residual module within each iteration, allowing the shared convolutional weights to process features modulated according to position and iteration. The modulation is initialized to the identity, and the CNN, generator, and data-consistency weight are optimized jointly on the target scan under the ZS-SSL partitioning.

\subsection{Iteration- and Coordinate-Conditioned Modulation Generation}
Let \(\mathbf{h}_{\ell}^{(i)}(\mathbf{c})\in\mathbb{R}^{C}\) denote the feature vector entering residual module \(\ell\) of the denoiser at unrolled iteration \(i\), where \(C\) is the number of feature channels. The coordinate vector \(\mathbf{c}\in[0,1]^{3}\) contains two normalized in-plane coordinates and the normalized index of the slice within the volume. The conditioning therefore carries three-dimensional position information while the CNN operates on two-dimensional slices. The INR-based modulation generator is conditioned on \(\mathbf{c}\) and \(i\) and produces channel-wise gain and bias fields, which modulate the features as

\begin{equation}
\widetilde{\mathbf{h}}_{\ell}^{(i)}(\mathbf{c})
= \boldsymbol{\alpha}(\mathbf{c},i)\odot\mathbf{h}_{\ell}^{(i)}(\mathbf{c})
+ \boldsymbol{\beta}(\mathbf{c},i),
\label{eq:p45}
\end{equation}

\noindent where
\(\boldsymbol{\alpha}(\mathbf{c},i),\boldsymbol{\beta}(\mathbf{c},i) \in\mathbb{R}^{C}\) are the gain and bias vectors, respectively, and \(\odot\) denotes element-wise multiplication. To form the coordinate-dependent part of the generator input, \(\mathbf{c}\) is mapped to \(\phi_B(\mathbf{c})\) through a fixed random Fourier encoding

\begin{equation}
\phi_B(\mathbf{c})=\begin{bmatrix}\sin(2\pi B^{\top}\mathbf{c}) \\ \cos(2\pi B^{\top}\mathbf{c})\end{bmatrix},\;B_{ab}\sim\mathcal{N}(0,\sigma_B^2), \label{eq:p47}
\end{equation}

\noindent where \(B\in\mathbb{R}^{3\times M}\) is a fixed random matrix whose columns represent \(M\) three-dimensional frequency vectors. The multiplication \(B^{\top}\mathbf{c}\) projects the three-dimensional coordinate vector onto these frequency vectors, producing \(M\) scalar values. Applying sine and cosine to the scaled projections yields the \(2M\)-dimensional encoding \(\phi_B(\mathbf{c})\). Each entry \(B_{ab}\), located in row \(a\) and column \(b\), is sampled independently from a zero-mean Gaussian distribution with standard deviation \(\sigma_B\), which controls the frequency scale of the encoding. The matrix \(B\) is sampled once and held fixed throughout training.

The unrolled iteration \(i\) is represented by a vector \(\mathbf{e}_i\) retrieved from a trainable embedding table. These embedding vectors are optimized jointly with the MLP and CNN under the self-supervised reconstruction objective. The concatenated vector \([\phi_B(\mathbf{c}),\mathbf{e}_i]\) forms the input to the INR-based modulation generator, whose shared MLP is followed by two linear output heads. Let \(\Delta\boldsymbol{\alpha}(\mathbf{c},i)\) and \(\Delta\boldsymbol{\beta}(\mathbf{c},i)\) denote the outputs of the gain and bias heads, respectively. These vectors represent residual corrections to unit gain and zero bias before scaling by \(\eta\). The gain and bias fields are then parameterized as

\begin{equation}
\boldsymbol{\alpha}(\mathbf{c},i)=\mathbf{1}+\eta\,\Delta\boldsymbol{\alpha}(\mathbf{c},i),\;\boldsymbol{\beta}(\mathbf{c},i)=\eta\,\Delta\boldsymbol{\beta}(\mathbf{c},i), \label{eq:p49}
\end{equation}

\noindent where \(\eta\) is a learnable scalar shared by the gain and bias fields, with initial value \(\eta_0 = 0.01\). The weights and biases of both output heads are initialized to zero, yielding \(\Delta\boldsymbol{\alpha}=\Delta\boldsymbol{\beta}=\mathbf{0}\) and hence \(\boldsymbol{\alpha}=\mathbf{1}\) and \(\boldsymbol{\beta}=\mathbf{0}\) at initialization. The modulation therefore starts as the identity transformation. The gain and bias coefficients are real-valued and are not restricted to the interval \([0,1]\), with \(\eta\) scaling their departures from the identity. No training instability was observed in the reported experiments. A single generator is shared across all unrolled iterations, and the same coefficient fields are reused in every residual module within each iteration. The iteration dependence of the generated fields enters only through \(\mathbf{e}_i\).

\subsection{Modulated Unrolled Reconstruction}
The denoiser \(\mathcal{R}\) represents a complex image with two channels containing its real and imaginary components, maps them to \(C\) features with an initial convolution, and passes them through \(L\) residual modules. Each module applies the modulation once at its input, before the first convolution, and the update for module \(\ell\) is written as

\begin{equation}
\mathbf{h}_{\ell+1}^{(i)}=\mathbf{h}_{\ell}^{(i)}+\rho\,\mathcal{C}_{\ell,2}\!\bigl(\operatorname{ReLU}\!\bigl(\mathcal{C}_{\ell,1}(\boldsymbol{\alpha}^{(i)}\odot\mathbf{h}_{\ell}^{(i)}+\boldsymbol{\beta}^{(i)})\bigr)\bigr), \label{eq:p53}
\end{equation}

\noindent where \(\mathcal{C}_{\ell,1}\) and \(\mathcal{C}_{\ell,2}\) are distinct \(3\times3\) convolutions without bias or feature normalization and \(\rho\) is a fixed residual scale. ReLU denotes the rectified linear unit. Applying the modulation before the first convolution lets the convolution aggregate neighborhood information from features already transformed according to position and stage, which differs from reweighting the outputs of a completed convolution. A final convolution with a global skip connection produces the two-channel output, which is converted back to a complex image for data consistency.

GUIDE initializes the image with the adjoint reconstruction \(\mathbf{x}^{(0)} = \mathbf{A}^{H}\mathbf{y}\) and performs \(K\) stages as

\begin{equation}
\begin{aligned}
\mathbf{z}^{(i)}
&= \mathcal{R}\!\left(\mathbf{x}^{(i)};\theta,\boldsymbol{\alpha}^{(i)},\boldsymbol{\beta}^{(i)}\right), \\
\mathbf{x}^{(i+1)}
&\approx (\mathbf{A}^{H}\mathbf{A}+\lambda\mathbf{I})^{-1}
(\mathbf{A}^{H}\mathbf{y}+\lambda\mathbf{z}^{(i)}),
\end{aligned}
\label{eq:p56}
\end{equation}

\noindent where \(\mathbf{A}\) and \(\mathbf{y}\) denote the encoding operator and the measurements supplied to data consistency in the current network evaluation, consistent with the sampling-set subscripts of \(\widehat{\mathbf{x}}\). Conjugate gradients implement the update, and \(\lambda\) is learned and shared across stages.

\subsection{Scan-Specific Training and Inference}
The trainable parameters \(\theta\) comprise the CNN weights, the INR-based modulation generator parameters, and the data-consistency weight \(\lambda\), and all of them are optimized jointly on the slices of the target scan. Training follows the ZS-SSL~\cite{ref09} procedure, with the samples outside the fixed validation subset repeatedly repartitioned into training and loss subsets so that each training example draws a different split. Validation on \(\Omega_{\mathrm{val}}\) determines early stopping, and the final image is reconstructed as \(\widehat{\mathbf{x}}_{\theta,\Omega}\) from all acquired measurements. This construction preserves the unmodulated ZS-SSL~\cite{ref09} network as the baseline, since setting \(\boldsymbol{\alpha}=\mathbf{1}\) and \(\boldsymbol{\beta}=\mathbf{0}\) removes the modulation from every residual module, and the baseline itself is trained without a modulation generator. The conditioning ablations retain only the iteration information or only the coordinates by replacing the other embedding with a learned constant of the same shape, and the combined configuration is the final GUIDE model.

\section{Experiments and Results}
\subsection{Datasets}
\subsubsection{fastMRI Knee}
The fastMRI experiment uses a single acquisition from the public multicoil knee dataset~\cite{ref23}. Coronal proton-density-weighted turbo-spin-echo data were acquired on a 1.5 T system (MAGNETOM Aera, Siemens Healthineers) with repetition time (TR)/echo time (TE) = 3150/32 ms, a refocusing flip angle of \(140^{\circ}\), an in-plane pixel spacing of 0.4375 mm, and a slice thickness of 3.0 mm. The volume contains 45 slices acquired with 15 receiver coils and an in-plane matrix of 320 \(\times\) 372. ESPIRiT~\cite{ref13} coil sensitivity maps are estimated slice by slice from the central \(24 \times 24\) region of k-space, which lies within the 24 central ACS lines used for undersampling. The fully sampled reference is obtained by conjugate-gradient SENSE~\cite{ref01} combination of the fully sampled data using these maps, and the undersampled inputs are generated retrospectively from the same data.

\subsubsection{MPRAGE}
The MPRAGE~\cite{ref24} experiment, approved by the Institutional Review Board of Sejong University on November 20, 2025 (SU-2025-062), uses a three-dimensional T1-weighted brain acquisition from a single subject scanned on a 3 T system (MAGNETOM Vida, Siemens Healthineers) with TR/TE/inversion time (TI) = 2800/3.16/900 ms, a flip angle of \(9^{\circ}\), and 1.0 mm isotropic voxels. The 64 receiver channels are compressed to 24 virtual coils through geometric coil compression~\cite{ref25}, and the prepared volume has a matrix of 256 \(\times\) 192 \(\times\) 256. The same acquisition is retrospectively undersampled at two acceleration factors. ESPIRiT sensitivity maps are estimated slice by slice from the central \(24 \times 24\) region of the compressed k-space, which coincides with the ACS region. The reference is formed by adjoint sensitivity-weighted combination of the fully sampled coil images using these maps.

\subsubsection{Diffusion MRI}
The diffusion experiment, performed under the same approval, uses a single in-vivo brain acquisition from one subject scanned on a 3 T system (MAGNETOM Vida, Siemens Healthineers) with a single-shot spin-echo EPI sequence at TR/TE = 4000/66 ms. The series contains 64 diffusion-weighted volumes at \(b = 1000~\mathrm{s/mm}^{2}\) and four \(b = 0\) volumes. Each volume has 26 slices with a matrix of 224 \(\times\) 224 and a voxel size of 1 \(\times\) 1 \(\times\) 5 mm. The 58 physical receiver channels are compressed to 16 virtual coils, and ESPIRiT sensitivity maps are estimated from a separate calibration scan. The acquisition is prospectively accelerated, and no fully sampled diffusion reference exists. Written informed consent was obtained from each participant.

\subsection{Experimental Setup}
\subsubsection{Undersampling Patterns}
The fastMRI acquisition is retrospectively undersampled along its single phase-encoding direction with a uniform pattern at \(R = 6\) with ACS, retaining 24 contiguous central ACS lines. MPRAGE is retrospectively undersampled with a two-dimensional controlled aliasing in parallel imaging results in higher acceleration (CAIPIRINHA)~\cite{ref26} pattern across its two phase-encoding directions at \(R = 12\) with ACS and \(R = 16\) with ACS, each retaining a centered \(24 \times 24\) ACS region. Throughout this paper, \(R\) denotes the acceleration of the sampling pattern before the ACS region is added. For MPRAGE, including all acquired samples gives net acceleration factors of approximately 10.63 and 13.61, respectively. The same two MPRAGE patterns without the ACS region, at net acceleration factors of 12 and 16, are evaluated in the supplementary material. These settings use the uncompressed 64-channel data, and ESPIRiT maps are estimated with the same kernel and threshold from the central \(48 \times 48\) region of the fully sampled k-space, which emulates a separate calibration scan. The diffusion acquisition is prospectively undersampled along one phase-encoding direction at \(R = 5\) with 6/8 partial Fourier and no ACS block, and coil calibration is supplied by the separate scan.

\subsubsection{Baseline Methods}
\begin{figure*}[!t]
\centering
\includegraphics[width=\textwidth,height=0.72\textheight,keepaspectratio]{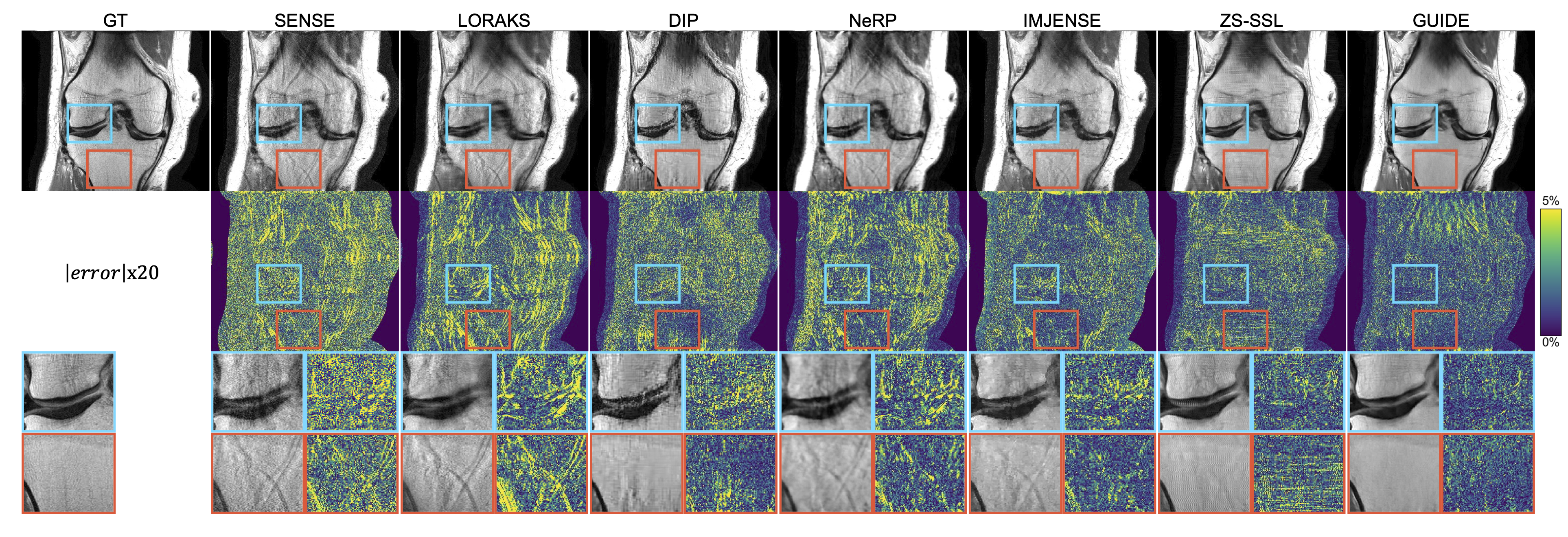}
\caption{fastMRI knee reconstruction with one-dimensional undersampling at \(R = 6\) with ACS. The top row shows the fully sampled reference and reconstructions from SENSE, LORAKS, DIP, NeRP, IMJENSE, ZS-SSL, and GUIDE. The middle row shows the corresponding magnitude error
maps relative to the maximum reference magnitude, multiplied by 20 so that the color scale spans errors of 0 to 5\%. The bottom panels show enlarged views of the two color-coded regions of interest in the reference, reconstructed images, and error maps.}
\label{fig:2}
\end{figure*}

\begin{table*}[!t]
\centering
\caption{Reference-based evaluation of fastMRI reconstruction at \(R = 6\) with ACS. Best values are in bold.}
\label{tab:1}
\begingroup
\begin{tabular*}{\textwidth}{@{\extracolsep{\fill}}llrrrrrrr@{}}
\toprule 
& & \textbf{SENSE} & \textbf{LORAKS} & \textbf{DIP} & \textbf{NeRP} & \textbf{IMJENSE} & \textbf{ZS-SSL} & \textbf{GUIDE} \\
\midrule
\multirow{6}{*}{\makecell{fastMRI\\\(R = 6\) with ACS}} 
& NRMSE$\downarrow$ & 0.1181 & 0.1081 & 0.1103 & 0.1111 & 0.0846 & 0.0951 & \textbf{0.0833} \\ 
& PSNR (dB)$\uparrow$ & 35.39 & 36.15 & 35.98 & 35.92 & 38.28 & 37.27 & \textbf{38.42} \\ 
& SSIM$\uparrow$ & 0.8535 & 0.8993 & 0.8922 & 0.8952 & 0.9161 & 0.9135 & \textbf{0.9393} \\ 
& HFEN$\downarrow$ & 0.5439 & 0.5053 & 0.5663 & 0.5674 & 0.4321 & 0.4194 & \textbf{0.3884} \\ 
& LPIPS$\downarrow$ & 0.2339 & 0.1993 & 0.2224 & 0.2946 & 0.1365 & \textbf{0.1119} & 0.1138 \\ 
& GMSD$\downarrow$ & 0.1137 & 0.1159 & 0.1099 & 0.1132 & 0.0840 & 0.0825 & \textbf{0.0735} \\
\bottomrule
\end{tabular*}
\endgroup
\end{table*}

GUIDE is compared with SENSE~\cite{ref01}, LORAKS~\cite{ref04}, DIP~\cite{ref07}, NeRP~\cite{ref10}, IMJENSE~\cite{ref11}, and ZS-SSL~\cite{ref09} on the reference-based experiments, spanning explicit regularization, convolutional image priors, and coordinate-based representations. SENSE provides conventional regularized reconstruction, and LORAKS adds structured low-rank regularization. DIP optimizes an untrained CNN with fixed coil sensitivity maps. The NeRP implementation fits a Fourier-feature MLP to a SENSE image of the target scan and then adapts it to the undersampled measurements, so its prior derives from the target acquisition rather than an earlier scan. IMJENSE jointly estimates the image and polynomial coil sensitivities via the INR network. ZS-SSL is the unmodulated unrolled network that GUIDE extends, and it is identical to the Base configuration of the conditioning ablation. The Iteration + Coordinate configuration is reported as GUIDE in all main comparisons. The diffusion comparison includes SENSE, ZS-SSL, and GUIDE.

\begin{figure*}[!b]
\centering
\includegraphics[width=\textwidth,height=0.69\textheight,keepaspectratio]{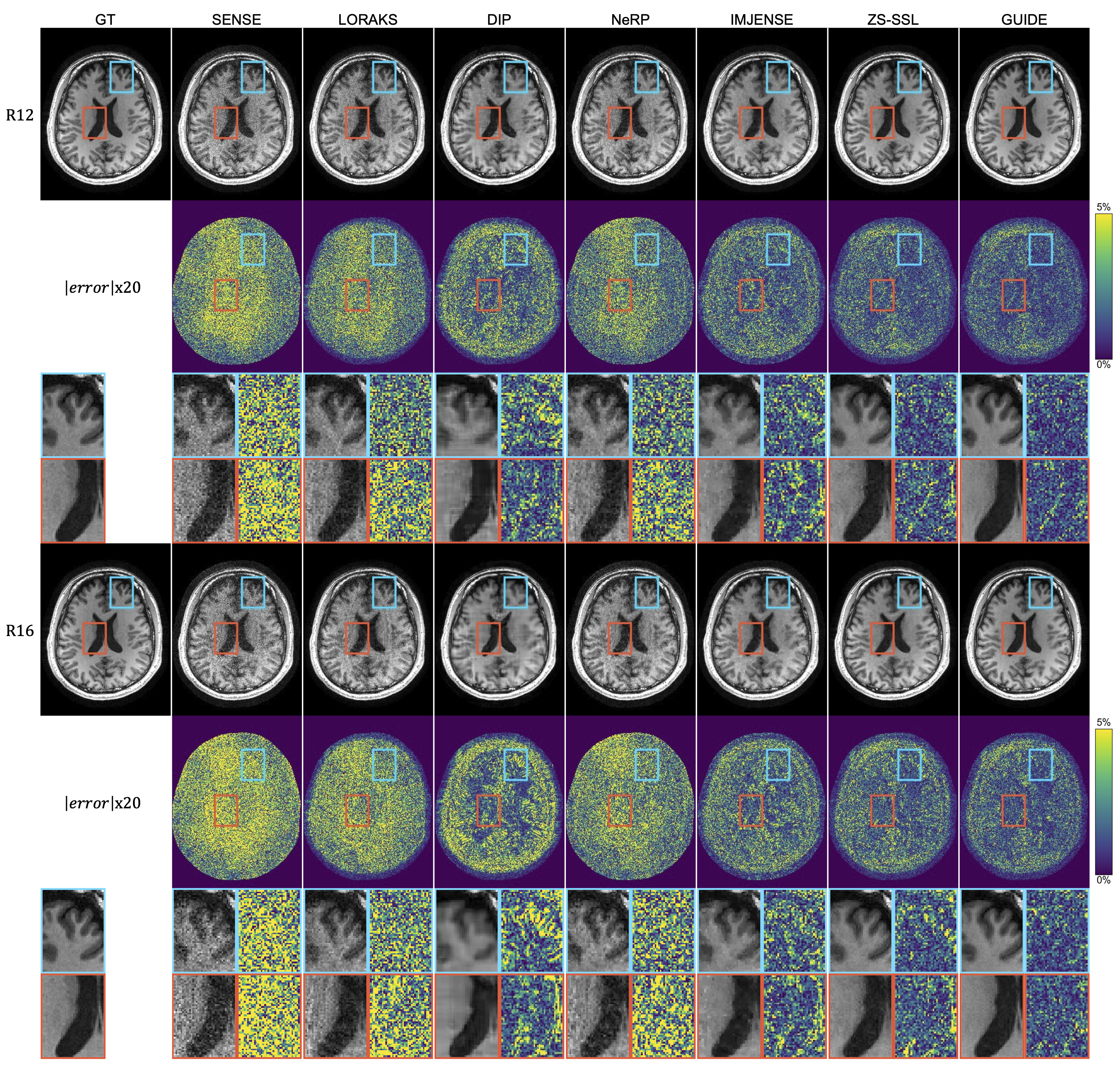}
\caption{MPRAGE reconstruction with two-dimensional CAIPIRINHA undersampling at \(R = 12\) with ACS (a) and \(R = 16\) with ACS (b). Within each group, the top row shows the fully sampled reference and reconstructions, and the middle row shows the corresponding magnitude error maps relative to the maximum reference magnitude, multiplied by 20 so that the color scale spans errors of 0 to 5\%. The bottom panels show enlarged views of the two color-coded regions of interest in the reference, reconstructed images, and error maps.}
\label{fig:3}
\end{figure*}

\subsubsection{Training and Implementation Details}
GUIDE uses eight unrolled stages with ten conjugate-gradient iterations per data-consistency update, a denoiser with 64 feature channels and 16 residual modules, and modulation fields shared across the modules within each stage. The modulation generator adds approximately 0.120 M parameters to the 1.219 M parameters of the unmodulated network, an increase of 9.8\%. All trainable components are optimized with Adam~\cite{ref27} at a learning rate of \(10^{-4}\). A fixed 20\% of the acquired samples is withheld for validation, and 25 partitions of the remaining samples supply the data-consistency and loss subsets in a 6:4 ratio~\cite{ref09}. Training is capped at 500 epochs with an early-stopping patience of 20 epochs.

For diffusion MRI, one network per configuration is trained jointly over all 68 volumes and 26 slices with identical sampling partitions across configurations, giving 1768 two-dimensional inputs. The diffusion runs use an early-stopping patience of five epochs for both GUIDE and ZS-SSL.

For the fastMRI and MPRAGE ACS baselines, SENSE uses up to 50 conjugate-gradient iterations with regularization weights of 0.01 and 0.001, respectively. LORAKS uses neighborhood radii of 4 and 3, ranks of 30 and 150, and regularization weights of 0.0005 and 0.05 for fastMRI and MPRAGE ACS, respectively. DIP is optimized for 20,000 iterations at a learning rate of 0.008. NeRP is refined for 3,000 iterations at a learning rate of \(10^{-4}\) after the prior fit. IMJENSE uses 1,500 iterations with initial learning rates of \(10^{-4}\) for the image representation and 0.1 for the coil sensitivity parameters, and a polynomial order of 15. Every method receives the sampling pattern of the corresponding acquisition.

All experiments were conducted on a workstation with an AMD Ryzen 9 9950X CPU, an NVIDIA H100 NVL GPU with 94 GB of memory, and 128 GB of RAM. SENSE and LORAKS were computed in MATLAB R2025a, and all neural network methods were trained and tested with Python 3.10 and PyTorch 2.4.1. Code will be made available at \url{https://github.com/mira-recon-lab/GUIDE-MRI} upon publication.

\subsubsection{Evaluation Protocol}
Reference-based evaluation uses magnitude images with a common coil-support mask applied to both the reference and reconstructions. Normalized root-mean-square error (NRMSE) and peak signal-to-noise ratio (PSNR) are computed over the valid volume. Structural similarity (SSIM)~\cite{ref28}, high-frequency error norm (HFEN)~\cite{ref29}, gradient magnitude similarity deviation (GMSD)~\cite{ref30}, and learned perceptual image patch similarity (LPIPS)~\cite{ref31} are computed using two-dimensional implementations on each slice and aggregated as a weighted mean, with weights proportional to the number of valid pixels in each slice. Reconstructions retain their native magnitude scale after deterministic corrections for input normalization and Fourier conventions, and no method is rescaled by fitting to the reference. Metric-specific intensity normalization is shared across methods within each acquisition.

Diffusion evaluation assesses downstream consistency without a fully sampled reference. Reconstructed volumes are processed with a standard FMRIB Software Library (FSL) pipeline, using eddy\_correct~\cite{ref32} for affine registration, Brain Extraction Tool (BET)~\cite{ref33} for a common brain mask, and diffusion tensor fitting~\cite{ref34} for fractional anisotropy (FA) and the principal direction (V1). For the reproducibility measure, the 64 diffusion directions are split into two interleaved subsets of 32 directions. A tensor is fitted separately to each subset using the same reference image obtained by averaging all four reconstructed \(b = 0\) volumes for that method. V1 reproducibility is quantified by the median sign-invariant angular discrepancy between the two principal directions within a common white-matter mask, defined as the brain mask intersected with SENSE-derived \(\mathrm{FA} > 0.2\). The four \(b = 0\) volumes further yield a reproducible-detail index, defined as the covariance within an eroded brain mask between the high-pass-filtered averages of two non-overlapping pairs of normalized repeats. This index measures high-frequency intensity structure shared between the repeat pairs. Uncorrelated noise contributes zero covariance in expectation. Crossing-fiber estimates use the ball-and-sticks model in FSL bedpostx~\cite{ref35} with up to three fiber populations and identical settings across methods, counting brain-mask voxels whose second-component fraction exceeds 5\%.

\begin{table*}[!t]
\centering
\caption{Reference-based evaluation of MPRAGE reconstruction with ACS. Best values within each acceleration setting are bold. Both settings use the same source volume.}
\label{tab:2}
\begingroup
\begin{tabular*}{\textwidth}{@{\extracolsep{\fill}}llrrrrrrr@{}}
\toprule 
& & \textbf{SENSE} & \textbf{LORAKS} & \textbf{DIP} & \textbf{NeRP} & \textbf{IMJENSE} & \textbf{ZS-SSL} & \textbf{GUIDE} \\
\midrule
\multirow{6}{*}{\makecell{MPRAGE\\\(R = 12\) with ACS}} 
& NRMSE$\downarrow$ & 0.1381 & 0.1141 & 0.1120 & 0.1146 & 0.0947 & 0.0836 & \textbf{0.0788} \\ 
& PSNR (dB)$\uparrow$ & 39.87 & 41.54 & 41.69 & 41.50 & 43.16 & 44.24 & \textbf{44.74} \\ 
& SSIM$\uparrow$ & 0.9264 & 0.9566 & 0.9612 & 0.9481 & 0.9752 & 0.9784 & \textbf{0.9802} \\ 
& HFEN$\downarrow$ & 0.2082 & 0.1988 & 0.2034 & 0.1974 & 0.1812 & 0.1616 & \textbf{0.1468} \\ 
& LPIPS$\downarrow$ & 0.1047 & 0.0677 & 0.0499 & 0.0674 & 0.0283 & 0.0206 & \textbf{0.0165} \\ 
& GMSD$\downarrow$ & 0.0664 & 0.0637 & 0.0571 & 0.0605 & 0.0429 & 0.0388 & \textbf{0.0327} \\
\midrule
\multirow{6}{*}{\makecell{MPRAGE\\\(R = 16\) with ACS}} 
& NRMSE$\downarrow$ & 0.1744 & 0.1328 & 0.1321 & 0.1328 & 0.1071 & 0.0977 & \textbf{0.0893} \\ 
& PSNR (dB)$\uparrow$ & 37.85 & 40.22 & 40.26 & 40.21 & 42.08 & 42.88 & \textbf{43.66} \\ 
& SSIM$\uparrow$ & 0.8970 & 0.9447 & 0.9502 & 0.9336 & 0.9682 & 0.9720 & \textbf{0.9755} \\ 
& HFEN$\downarrow$ & 0.2597 & 0.2444 & 0.2466 & 0.2381 & 0.2121 & 0.1993 & \textbf{0.1722} \\ 
& LPIPS$\downarrow$ & 0.1453 & 0.0843 & 0.0645 & 0.0830 & 0.0385 & 0.0298 & \textbf{0.0221} \\ 
& GMSD$\downarrow$ & 0.0881 & 0.0816 & 0.0718 & 0.0769 & 0.0556 & 0.0524 & \textbf{0.0414} \\
\bottomrule
\end{tabular*}
\endgroup
\end{table*}

\subsection{fastMRI Reconstruction With 1D Undersampling}
Fig.~\ref{fig:2} and Table~\ref{tab:1} compare the fastMRI reconstructions at \(R = 6\) with ACS. GUIDE gives the best value for five of the six metrics. Relative to ZS-SSL, the unmodulated counterpart of GUIDE, NRMSE decreases by 12.4\% and PSNR increases by 1.15 dB to 38.42 dB. The structure-sensitive measures improve as well, with reductions of 7.4\% in HFEN and 10.9\% in GMSD and a 2.82\% increase in SSIM. Only LPIPS increases, by 1.7\%. The modulation therefore improves overall fidelity and structural similarity, with lower high-frequency and gradient-based errors, despite a small increase in LPIPS.

IMJENSE is the strongest comparator in NRMSE and PSNR. GUIDE improves on it by a small margin in these two measures, reducing NRMSE by 1.5\% and increasing PSNR by 0.14 dB. It also improves the structure-sensitive measures, with reductions of 10.1\% in HFEN, 12.5\% in GMSD, and 16.6\% in LPIPS and a 2.53\% increase in SSIM. The error maps and enlarged regions in Fig.~\ref{fig:2} show reduced residual errors for GUIDE relative to ZS-SSL and IMJENSE, including less pronounced banding relative to ZS-SSL.

\subsection{MPRAGE Reconstruction With 2D Undersampling}
Fig.~\ref{fig:3} and Table~\ref{tab:2} show the MPRAGE results at \(R = 12\) with ACS and \(R = 16\) with ACS. GUIDE gives the best value for all six metrics at both accelerations. At \(R = 12\) with ACS, relative to ZS-SSL, NRMSE decreases by 5.7\% and PSNR increases by 0.50 dB. The structure-sensitive measures also improve, with reductions of 9.2\% in HFEN, 15.7\% in GMSD, and 19.9\% in LPIPS and a 0.18\% increase in SSIM. The margins over IMJENSE are larger, including a 16.8\% reduction in NRMSE and a 41.7\% reduction in LPIPS.

Every gain over ZS-SSL grows at \(R = 16\) with ACS. NRMSE decreases by 8.6\% and PSNR increases by 0.78 dB, with reductions of 13.6\% in HFEN, 21.0\% in GMSD, and 25.8\% in LPIPS and a 0.36\% increase in SSIM. Relative to IMJENSE, NRMSE and LPIPS decrease by 16.6\% and 42.6\%. Because the two settings share one source volume and processing pipeline, this within-volume comparison suggests that conditioning becomes more beneficial at higher acceleration in this acquisition. The error maps and enlarged regions in Fig.~\ref{fig:3} show lower residual errors for GUIDE than for ZS-SSL at \(R = 16\) with ACS, particularly in the deep-brain region.

Without the ACS region, GUIDE gives the best value for all six metrics at \(R = 16\) and for five of the six at \(R = 12\), where ZS-SSL retains a slightly higher SSIM (Table~S1 and Fig.~S1). The NRMSE reduction relative to ZS-SSL grows from 5.9\% at \(R = 12\) to 7.6\% at \(R = 16\), following the trend observed with ACS.

\subsection{Ablation Study}
Table~\ref{tab:3} compares four conditioning configurations across fastMRI with 1D undersampling at \(R = 6\) with ACS and MPRAGE with 2D undersampling at \(R = 12\) with ACS and \(R = 16\) with ACS. Base disables the modulation. Iteration and Coordinate retain only the named conditioning input, with the other embedding replaced by a learned constant of the same shape. Iteration + Coordinate retains both inputs and is the configuration reported as GUIDE in the main comparisons. Each configuration is trained separately, and percentage changes are reported relative to Base in the same sampling setting.

\begin{table*}[!t]
\centering
\caption{Conditioning ablation across fastMRI and MPRAGE acquisitions with ACS. Base is the unmodulated configuration. Iteration and Coordinate retain only the named conditioning input, whereas Iteration + Coordinate retains both. Best values within each acquisition setting are bold. NRMSE and PSNR are computed over the valid volume, whereas SSIM, HFEN, LPIPS, and GMSD are computed per slice and averaged using valid-pixel counts as weights.}
\label{tab:3}
\begingroup
\begin{tabular*}{\textwidth}{@{\extracolsep{\fill}}llrrrr@{}}
\toprule 
& & \textbf{Base} & \textbf{Iteration} & \textbf{Coordinate} & \shortstack{\textbf{Iteration +}\\\textbf{Coordinate}} \\
\midrule
\multirow{6}{*}{\makecell{fastMRI\\\(R = 6\) with ACS}} 
& NRMSE$\downarrow$ & 0.0951 & \textbf{0.0804} & 0.0842 & 0.0833 \\ 
& PSNR (dB)$\uparrow$ & 37.27 & \textbf{38.72} & 38.32 & 38.42 \\ 
& SSIM$\uparrow$ & 0.9135 & 0.9355 & 0.9376 & \textbf{0.9393} \\ 
& HFEN$\downarrow$ & 0.4194 & 0.3996 & 0.4025 & \textbf{0.3884} \\ 
& LPIPS$\downarrow$ & \textbf{0.1119} & 0.1157 & 0.1220 & 0.1138 \\ 
& GMSD$\downarrow$ & 0.0825 & 0.0796 & 0.0756 & \textbf{0.0735} \\
\midrule
\multirow{6}{*}{\makecell{MPRAGE\\\(R = 12\) with ACS}} 
& NRMSE$\downarrow$ & 0.0836 & 0.0802 & 0.0797 & \textbf{0.0788} \\ 
& PSNR (dB)$\uparrow$ & 44.24 & 44.59 & 44.65 & \textbf{44.74} \\ 
& SSIM$\uparrow$ & 0.9784 & 0.9791 & \textbf{0.9808} & 0.9802 \\ 
& HFEN$\downarrow$ & 0.1616 & 0.1508 & 0.1489 & \textbf{0.1468} \\ 
& LPIPS$\downarrow$ & 0.0206 & 0.0179 & \textbf{0.0159} & 0.0165 \\ 
& GMSD$\downarrow$ & 0.0388 & 0.0354 & 0.0332 & \textbf{0.0327} \\
\midrule
\multirow{6}{*}{\makecell{MPRAGE\\\(R = 16\) with ACS}} 
& NRMSE$\downarrow$ & 0.0977 & 0.0923 & 0.0913 & \textbf{0.0893} \\ 
& PSNR (dB)$\uparrow$ & 42.88 & 43.38 & 43.47 & \textbf{43.66} \\ 
& SSIM$\uparrow$ & 0.9720 & 0.9729 & \textbf{0.9759} & 0.9755 \\ 
& HFEN$\downarrow$ & 0.1993 & 0.1795 & 0.1787 & \textbf{0.1722} \\ 
& LPIPS$\downarrow$ & 0.0298 & 0.0247 & \textbf{0.0211} & 0.0221 \\ 
& GMSD$\downarrow$ & 0.0524 & 0.0463 & 0.0431 & \textbf{0.0414} \\
\bottomrule
\end{tabular*}
\endgroup
\end{table*}

\begin{figure*}[!t]
\centering
\includegraphics[width=\textwidth,height=0.72\textheight,keepaspectratio]{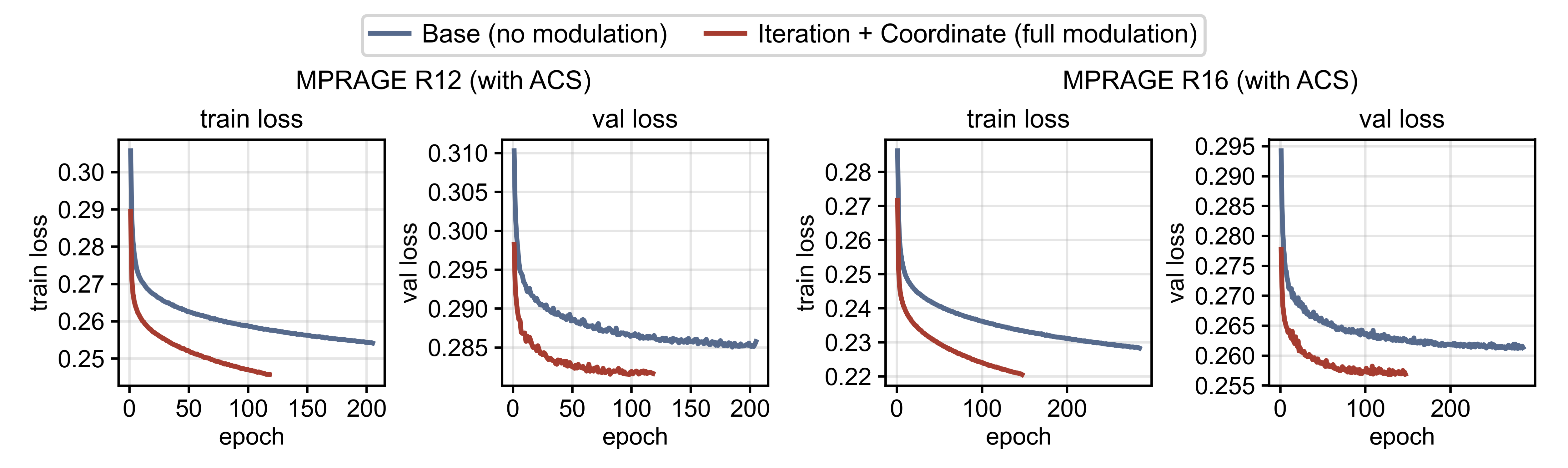}
\caption{Training and validation loss trajectories of Base and Iteration + Coordinate (GUIDE) for MPRAGE at \(R = 12\) with ACS and \(R = 16\) with ACS. From left to right, the panels show the training and validation losses at \(R = 12\) with ACS, followed by those at \(R = 16\) with ACS. The horizontal axis counts training epochs, and each trajectory ends at its run's early-stopping epoch. Both configurations use an early-stopping patience of 20 epochs.}
\label{fig:4}
\end{figure*}

In the 1D undersampling experiments on the fastMRI dataset, Iteration conditioning gives the largest NRMSE reduction of 15.5\%, compared with 11.5\% for Coordinate and 12.4\% for the combined configuration. The corresponding PSNR gains are 1.45, 1.05, and 1.15 dB. The combined configuration gives the best SSIM, HFEN, and GMSD, with a 2.82\% increase in SSIM and reductions of 7.4\% in HFEN and 10.9\% in GMSD. Base retains the lowest LPIPS, which the combined configuration exceeds by 1.7\%.

In the 2D undersampling experiments on the MPRAGE dataset with ACS, the ordering changes, and Coordinate conditioning outperforms Iteration conditioning on all six measures at both accelerations. The NRMSE reductions for Iteration, Coordinate, and Iteration + Coordinate are 4.1\%, 4.7\%, and 5.7\% at \(R = 12\) with ACS and 5.5\%, 6.6\%, and 8.6\% at \(R = 16\) with ACS. The combined configuration gives the lowest NRMSE, HFEN, and GMSD and the highest PSNR in both settings, while Coordinate alone gives the best SSIM and LPIPS, with LPIPS reductions of 22.8\% and 29.2\% at \(R = 12\) with ACS and \(R = 16\) with ACS, respectively. Without the ACS region (Table~S2), Iteration gives lower NRMSE and higher PSNR than Coordinate at both accelerations, and the combined configuration gives the lowest NRMSE, HFEN, LPIPS, and GMSD and the highest PSNR.

Each conditioning input improves most metrics on its own, with their relative advantages depending on the dataset and metric. Iteration produces lower NRMSE and higher PSNR than Coordinate on fastMRI, whereas Coordinate outperforms Iteration across all six metrics on MPRAGE with ACS. The combined configuration achieves the lowest HFEN and GMSD across all three sampling settings, motivating its use as GUIDE in the main comparisons.

\begin{figure*}[!t]
\centering
\includegraphics[width=\textwidth,height=0.72\textheight,keepaspectratio]{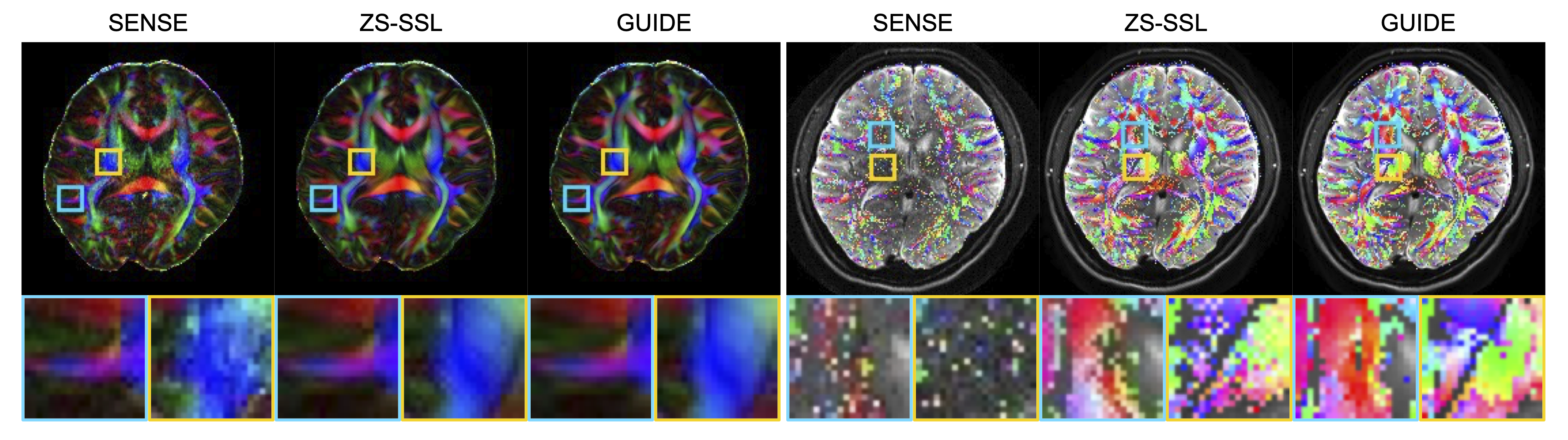}
\caption{Downstream diffusion MRI maps from prospectively accelerated \(R = 5\) data reconstructed with SENSE, ZS-SSL, and GUIDE. (a) Directionally encoded FA maps, in which red, green, and blue indicate the left-right, anterior-posterior, and superior-inferior components of the principal diffusion direction (V1) and intensity is weighted by FA. (b) Second-fiber orientation maps, in which voxels satisfying \(f_2 > 0.05\) are colored by the second-fiber direction in the same convention and overlaid on reconstructed \(b = 0\) images. For each map type, the yellow and cyan boxes indicate the two regions enlarged below.}
\label{fig:5}
\end{figure*}

Fig.~\ref{fig:4} shows the training behavior of MPRAGE runs with ACS. Relative to Base, the combined configuration reaches early stopping after 118 versus 205 epochs at \(R = 12\) with ACS and 147 versus 285 epochs at \(R = 16\) with ACS, corresponding to 42.4\% and 48.4\% fewer epochs, respectively, while achieving 1.24\% and 1.67\% lower best validation losses. On an NVIDIA H100 NVL GPU, the combined configuration took longer per epoch than Base, 1.14 times at \(R = 12\) with ACS (about 747 s versus 654 s) and 1.15 times at \(R = 16\) with ACS (about 748 s versus 653 s), but shorter trajectories offset this cost, and the estimated total training time was reduced at both \(R = 12\) with ACS (about 24.5 h versus 37.2 h) and \(R = 16\) with ACS (about 30.5 h versus 51.7 h). These estimates were obtained by multiplying the measured first-epoch duration, including validation and checkpoint saving, by the corresponding stopping epoch count. The mean inference time per 256-slice volume, measured over three repetitions after one warm-up pass, increased from 9.93 to 10.75 s at \(R = 12\) with ACS and from 9.95 to 10.76 s at \(R = 16\) with ACS, adding approximately 0.8 s per volume.

\subsection{Diffusion MRI Reconstruction and Downstream Evaluation}
Fig.~\ref{fig:5} illustrates the spatial coherence of the diffusion orientations estimated after GUIDE reconstruction. In the V1 enlargements, GUIDE shows less mottled direction-color variation at the blue-green transition in the yellow region of interest (ROI) and more continuous horizontal bands with clearer separation from adjacent dark regions in the cyan ROI. A smaller split-half V1 angular discrepancy indicates greater within-scan consistency. Across the common white-matter mask over all slices, the median discrepancy is \(8.19^{\circ}\) for GUIDE, compared with \(9.11^{\circ}\) for ZS-SSL and \(16.86^{\circ}\) for SENSE, corresponding to reductions of 10.1\% and 51.4\%, respectively.

The second-fiber maps display the estimated orientation of a second fiber component in voxels where its estimated fraction satisfies \(f_2 > 0.05\). In the enlargements, GUIDE shows more extensive and spatially continuous second-component color coverage, with fewer grayscale gaps in the yellow ROI and a more continuous red/pink band in the cyan ROI. Both selected ROIs contain more voxels satisfying this threshold after GUIDE reconstruction than after either comparison method. Across the common brain mask, GUIDE yields 147,680 such voxels, compared with 140,020 for ZS-SSL and 78,034 for SENSE. These counts describe the spatial extent of second-component detection at the specified threshold.

As complementary evidence, GUIDE also achieves the highest reproducible-detail index, averaged with equal weight across all 26 slices, exceeding ZS-SSL by 3.1\% and SENSE by 6.8\%. The higher index indicates that the improved orientation consistency and broader second-component detection are accompanied by greater repeat-consistent \(b = 0\) intensity covariance.

\section{Discussion and Conclusion}
\subsection{Roles of Coordinate and Iteration Conditioning}
\begin{figure*}[!t]
\centering
\includegraphics[width=\textwidth,height=0.64\textheight,keepaspectratio]{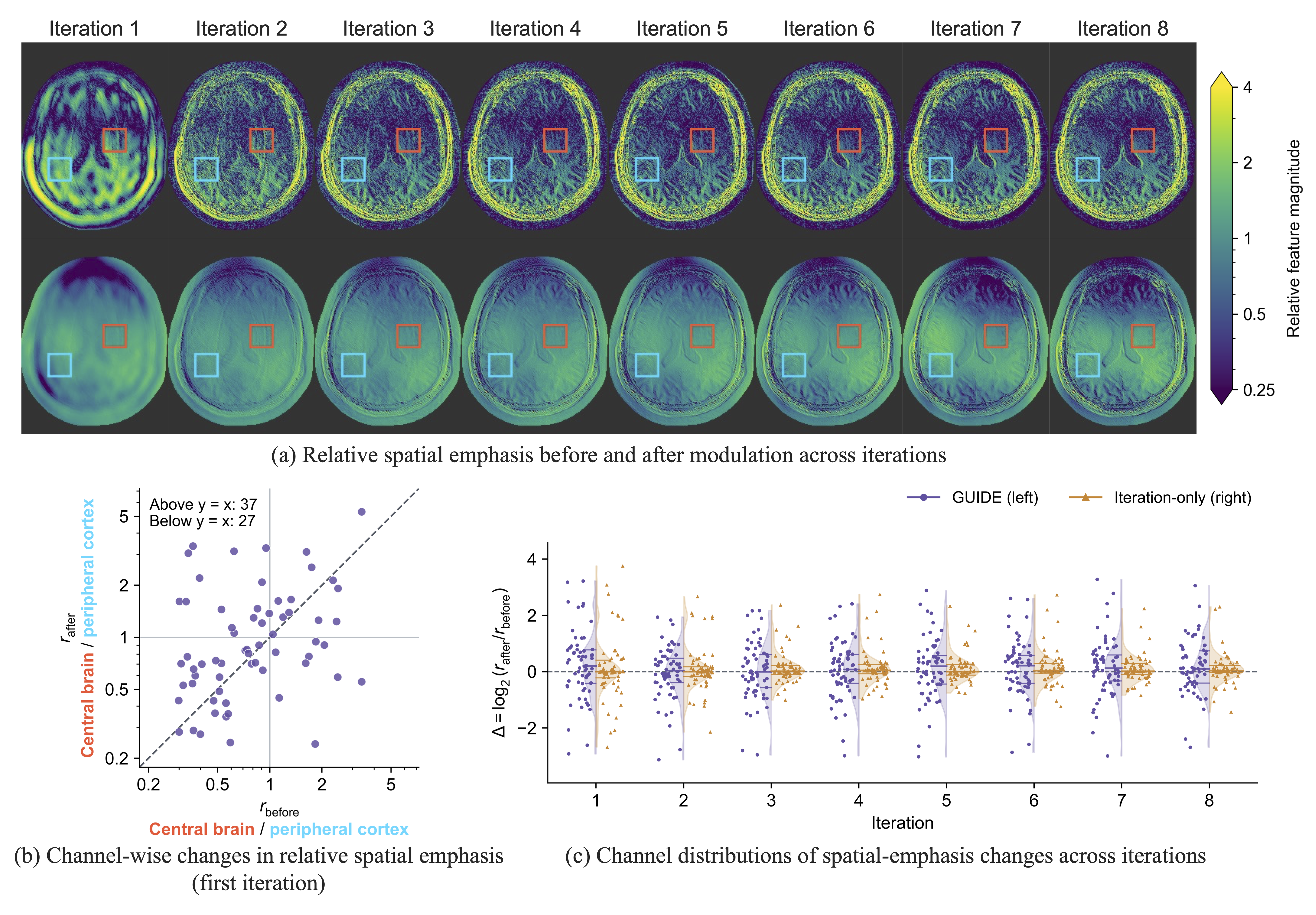}
\caption{Spatial and iteration-dependent effects of the modulator on CNN features for MPRAGE at \(R = 16\) with ACS. Features are extracted at the input to the first residual module on slice 90 during inference using all acquired samples. Orange and cyan boxes mark fixed \(32 \times 32\) central-brain and peripheral-cortical ROIs, respectively.
(a) A representative GUIDE channel before (top) and after (bottom) modulation across eight iterations. Each absolute feature map is normalized by its own mean within a common CSM-derived support mask, with a shared logarithmic color scale of \(0.25\)--\(4\).
(b) Central-to-peripheral ROI mean absolute feature magnitude ratios before and after modulation, \(r_{\mathrm{before}}\) and \(r_{\mathrm{after}}\), for all 64 GUIDE channels at iteration 1. The dashed diagonal denotes an unchanged regional ratio, and the unit reference lines denote equal regional mean magnitudes.
(c) Distributions of \(\Delta = \log_2(r_{\mathrm{after}}/r_{\mathrm{before}})\) across all 64 channels at each iteration for GUIDE (Iteration + Coordinate, left) and Iteration-only (right). Distributions are displayed as half-violins with individual channel values and quartile lines. The horizontal dashed line at \(\Delta = 0\) denotes an unchanged regional ratio. Positive and negative values indicate increases and decreases in the central-to-peripheral feature magnitude ratio, respectively.}
\label{fig:6}
\end{figure*}

A shared CNN responds to its input but does not identify the location or the reconstruction stage at which a feature is processed. Coordinate and iteration conditioning supply this context through channel-wise gains and biases, so the same filters process differently modulated features while the weight sharing and data-consistency structure of the unrolled network remain unchanged. Adaptation of the feature representation is thereby separated from duplication of the convolutional backbone.

The ablation rankings do not support a fixed division of roles between the two inputs. Within the same MPRAGE volume and two-dimensional pattern, Coordinate outperforms Iteration on all six measures with the ACS region, whereas Iteration gives the lower NRMSE and higher PSNR without it (Table~S2). The relative benefit of each input thus changes between two settings that share the anatomy and contrast, although these settings also differ in coil compression and sensitivity calibration. The combined configuration gives the lowest NRMSE, HFEN, and GMSD in every MPRAGE setting, and the evidence therefore favors joint conditioning over assigning a fixed role to either input.

To test whether these gains simply reflect added capacity, two additional configurations were trained on MPRAGE at \(R = 16\) with ACS. In the first, the unmodulated network was deepened from 16 to 18 residual modules, giving it 2.08\% more parameters than GUIDE. Its NRMSE improves by only 1.0\% over Base, whereas GUIDE achieves 7.7\% lower NRMSE and 0.69 dB higher PSNR than this control. In the second, the generator was extended with a block-index embedding so that each residual module receives its own modulation fields. Relative to GUIDE, this extension reduces NRMSE by only 0.22\% in the original run and 0.11\% in an independent retraining. Estimates from the original training logs indicate approximately 96\% longer total training for the original block-conditioned run than for GUIDE. These controls suggest that parameter count alone does not explain the observed improvement and support sharing one set of modulation fields across residual modules within each stage as an efficient design in this setting.

The modulator redistributes relative spatial emphasis differently across channels and iterations. To quantify this redistribution, we define \(r\) as the mean absolute feature magnitude in the central ROI divided by that in the peripheral ROI. Taking absolute values avoids cancellation between positive and negative activations, while ROI averaging summarizes regional feature magnitude. Any multiplicative scaling shared by the two regions cancels in this ratio, allowing changes in their relative feature magnitudes to be distinguished from uniform amplification. For visualization in Fig.~\ref{fig:6}(a), each absolute feature map is divided by its own mean within the common CSM-derived support mask, leaving \(r\) unchanged. For the representative channel, \(r\) increases after modulation at every iteration. At iteration 8, \(r\) changes from 0.6099 to 1.0536, reducing the initial peripheral predominance and bringing the regional magnitudes close to balance. Across all 64 channels at iteration 1, relative emphasis shifts toward the central ROI in 37 channels and toward the peripheral ROI in 27 channels, as shown in Fig.~\ref{fig:6}(b). The representative channel thus illustrates one response within a heterogeneous set of spatial transformations.

Fig.~\ref{fig:6}(c) compares the channel distributions of the regional-ratio change, \(\Delta = \log_2(r_{\mathrm{after}}/r_{\mathrm{before}})\), between GUIDE and Iteration-only at each iteration. Both configurations use iteration information, while GUIDE additionally incorporates spatial coordinates. To quantify variation across iterations, the population standard deviation of \(\Delta\) over eight iterations is computed for each channel and then summarized by its median across all 64 channels. This value is 0.2279 for GUIDE and 0.1583 for Iteration-only, indicating greater variation across iterations for GUIDE by this measure in the illustrated slice and ROI pair. Iteration-only can alter regional ratios through its additive bias despite spatially uniform modulation coefficients. These ratios therefore reflect the combined effects of the modulation coefficients and the incoming features. These quantities describe CNN feature activations rather than MRI signal intensities. Together with the conditioning ablation, these descriptive observations of the jointly optimized CNN and generator are consistent with coordinate- and iteration-dependent adaptation of the shared CNN representations.

\subsection{Implications for Scan-Specific MRI Reconstruction}
Coordinate conditioning is well suited to the scan-specific setting because each coordinate refers to a fixed location within the single acquisition being optimized, and iteration conditioning adds context tied to the progress of the unrolled reconstruction. Both inputs are available without a training cohort or an auxiliary acquisition, and the acquisition model, the self-supervised objective, and the data-consistency structure remain those of the unmodulated method.

Across the evaluated settings, this design is broadly useful. GUIDE gives the best value for all six metrics on MPRAGE at both accelerations and for five of the six on fastMRI, and within the same MPRAGE volume every gain grows from \(R = 12\) with ACS to \(R = 16\) with ACS, suggesting that feature adaptation becomes more valuable as undersampling strengthens. On prospectively accelerated diffusion data, improved fiber-orientation reproducibility is accompanied by a higher reproducible-detail index, supporting improved consistency together with preservation of repeat-consistent high-frequency structure. The evaluation methodology may itself be useful beyond this work, because scan-specific studies often lack fully sampled references.

\subsection{Limitations and Future Work}
The principal limitation is training time, inherited largely from the unrolled ZS-SSL backbone. Per-scan optimization traverses the full unrolled network at every training step, with the conjugate-gradient data-consistency updates at each stage accounting for much of the computation. Scan-specific methods without unrolling, such as DIP, NeRP, and IMJENSE, are markedly less expensive to fit, so the cost is a property of the unrolled data-consistency architecture rather than of scan-specific learning as such. The faster convergence observed on MPRAGE mitigates this cost only in part.
Systematic comparisons of peak memory under matched hardware, precision, and batch-size settings are also needed, as retaining modulation activations for backpropagation can increase the memory footprint.

The evaluation is also based on a small number of acquisitions and training runs. Each acquisition type is represented by a single scan, the two MPRAGE settings share one source volume, only the diffusion acquisition is prospectively accelerated, and most comparisons rest on single training runs, so small differences between conditioning variants should be interpreted cautiously and rankings are compared within each evaluation setting. The mechanistic evidence shares this limit, because the feature visualization and the capacity and block-conditioning controls cover one configuration on MPRAGE at \(R = 16\) with ACS, and the sampling-setting-dependent ablation rankings caution against assigning fixed roles to the two conditioning inputs. 

The modulation generator and the CNN backbone are optimized jointly, which is how GUIDE is intended to be used, so the comparison with the separately trained baseline evaluates the complete method. This joint optimization does not, however, separate the direct effect of the modulation from the adaptation of the backbone to it, and the feature analysis likewise describes the co-adapted network. Training the generator on a frozen pretrained baseline backbone would allow these two contributions to be distinguished.

Diffusion evaluation is limited by the absence of a fully sampled reference. Split-half agreement and the reproducible-detail index assess within-scan consistency, whereas the second-fiber count describes the extent of component detection at a specified threshold. None of these measures directly establishes anatomical accuracy. Reference acquisitions, controlled phantoms, and independent repeat measurements would help distinguish reduced variability from systematic reconstruction bias.

\subsection{Conclusion}
We introduced GUIDE, a scan-specific self-supervised reconstruction framework in which an INR maps spatial coordinates and a learned iteration embedding to gain and bias fields that modulate a weight-shared unrolled CNN. The modulation enables spatially and iteration-dependent feature processing while preserving convolutional weight sharing, the self-supervised objective, and the data-consistency structure. Across the three main reference-based settings, GUIDE gives the best value for five of six metrics on fastMRI and all six metrics on MPRAGE with ACS at both accelerations. Within the same MPRAGE volume, improvements over ZS-SSL are larger at \(R = 16\) with ACS than at \(R = 12\) with ACS. The combined conditioning also gives the lowest HFEN and GMSD across all three main ablation settings. On prospectively accelerated diffusion MRI, GUIDE improves fiber-orientation consistency between interleaved direction subsets and achieves a higher reproducible-detail index. These results support conditioning a weight-shared denoiser on position and reconstruction iteration as an effective extension of scan-specific self-supervised MRI reconstruction.

\bibliographystyle{IEEEtran}
\bibliography{references}

@article{ref01,
  author = {Pruessmann, Klaas P. and Weiger, Markus and Scheidegger, Markus B. and Boesiger, Peter},
  title = {{SENSE}: Sensitivity encoding for fast {MRI}},
  journal = {Magn. Reson. Med.},
  volume = {42},
  number = {5},
  pages = {952--962},
  year = {1999},
  month = nov,
  doi = {10.1002/(SICI)1522-2594(199911)42:5<952::AID-MRM16>3.0.CO;2-S},
  note = {doi: \href{https://doi.org/10.1002/(SICI)1522-2594(199911)42:5<952::AID-MRM16>3.0.CO;2-S}{\nolinkurl{10.1002/(SICI)1522-2594(199911)42:5<952::AID-MRM16>3.0.CO;2-S}}}
}

@article{ref02,
  author = {Griswold, Mark A. and Jakob, Peter M. and Heidemann, Robin M. and Nittka, Mathias and Jellus, Vladimir and Wang, Jianmin and Kiefer, Berthold and Haase, Axel},
  title = {Generalized autocalibrating partially parallel acquisitions ({GRAPPA})},
  journal = {Magn. Reson. Med.},
  volume = {47},
  number = {6},
  pages = {1202--1210},
  year = {2002},
  month = jun,
  doi = {10.1002/mrm.10171},
  note = {doi: \href{https://doi.org/10.1002/mrm.10171}{\nolinkurl{10.1002/mrm.10171}}}
}

@article{ref03,
  author = {Lustig, Michael and Donoho, David and Pauly, John M.},
  title = {Sparse {MRI}: The application of compressed sensing for rapid {MR} imaging},
  journal = {Magn. Reson. Med.},
  volume = {58},
  number = {6},
  pages = {1182--1195},
  year = {2007},
  month = dec,
  doi = {10.1002/mrm.21391},
  note = {doi: \href{https://doi.org/10.1002/mrm.21391}{\nolinkurl{10.1002/mrm.21391}}}
}

@article{ref04,
  author = {Haldar, Justin P.},
  title = {Low-rank modeling of local {$k$}-space neighborhoods ({LORAKS}) for constrained {MRI}},
  journal = {IEEE Trans. Med. Imag.},
  volume = {33},
  number = {3},
  pages = {668--681},
  year = {2014},
  month = mar,
  doi = {10.1109/TMI.2013.2293974},
  note = {doi: \href{https://doi.org/10.1109/TMI.2013.2293974}{\nolinkurl{10.1109/TMI.2013.2293974}}}
}

@article{ref05,
  author = {Hammernik, Kerstin and Klatzer, Teresa and Kobler, Erich and Recht, Michael P. and Sodickson, Daniel K. and Pock, Thomas and Knoll, Florian},
  title = {Learning a variational network for reconstruction of accelerated {MRI} data},
  journal = {Magn. Reson. Med.},
  volume = {79},
  number = {6},
  pages = {3055--3071},
  year = {2018},
  month = jun,
  doi = {10.1002/mrm.26977},
  note = {doi: \href{https://doi.org/10.1002/mrm.26977}{\nolinkurl{10.1002/mrm.26977}}}
}

@article{ref06,
  author = {Aggarwal, Hemant K. and Mani, Merry P. and Jacob, Mathews},
  title = {{MoDL}: Model-based deep learning architecture for inverse problems},
  journal = {IEEE Trans. Med. Imag.},
  volume = {38},
  number = {2},
  pages = {394--405},
  year = {2019},
  month = feb,
  doi = {10.1109/TMI.2018.2865356},
  note = {doi: \href{https://doi.org/10.1109/TMI.2018.2865356}{\nolinkurl{10.1109/TMI.2018.2865356}}}
}

@article{ref07,
  author = {Ulyanov, Dmitry and Vedaldi, Andrea and Lempitsky, Victor},
  title = {Deep image prior},
  journal = {Int. J. Comput. Vis.},
  volume = {128},
  number = {7},
  pages = {1867--1888},
  year = {2020},
  month = jul,
  doi = {10.1007/s11263-020-01303-4},
  note = {doi: \href{https://doi.org/10.1007/s11263-020-01303-4}{\nolinkurl{10.1007/s11263-020-01303-4}}}
}

@article{ref08,
  author = {Yaman, Burhaneddin and Hosseini, Seyed Amir Hossein and Moeller, Steen and Ellermann, Jutta and U{\u g}urbil, K{\^a}mil and Ak{\c c}akaya, Mehmet},
  title = {Self-supervised learning of physics-guided reconstruction neural networks without fully sampled reference data},
  journal = {Magn. Reson. Med.},
  volume = {84},
  number = {6},
  pages = {3172--3191},
  year = {2020},
  month = dec,
  doi = {10.1002/mrm.28378},
  note = {doi: \href{https://doi.org/10.1002/mrm.28378}{\nolinkurl{10.1002/mrm.28378}}}
}

@inproceedings{ref09,
  author = {Yaman, Burhaneddin and Hosseini, Seyed Amir Hossein and Ak{\c c}akaya, Mehmet},
  title = {Zero-shot self-supervised learning for {MRI} reconstruction},
  booktitle = {Proc. Int. Conf. Learn. Represent. (ICLR)},
  year = {2022},
  url = {https://openreview.net/forum?id=085y6YPaYjP}
}

@article{ref10,
  author = {Shen, Liyue and Pauly, John and Xing, Lei},
  title = {{NeRP}: Implicit neural representation learning with prior embedding for sparsely sampled image reconstruction},
  journal = {IEEE Trans. Neural Netw. Learn. Syst.},
  volume = {35},
  number = {1},
  pages = {770--782},
  year = {2024},
  month = jan,
  doi = {10.1109/TNNLS.2022.3177134},
  note = {doi: \href{https://doi.org/10.1109/TNNLS.2022.3177134}{\nolinkurl{10.1109/TNNLS.2022.3177134}}}
}

@article{ref11,
  author = {Feng, Ruimin and Wu, Qing and Feng, Jie and She, Huajun and Liu, Chunlei and Zhang, Yuyao and Wei, Hongjiang},
  title = {{IMJENSE}: Scan-specific implicit representation for joint coil sensitivity and image estimation in parallel {MRI}},
  journal = {IEEE Trans. Med. Imag.},
  volume = {43},
  number = {4},
  pages = {1539--1553},
  year = {2024},
  month = apr,
  doi = {10.1109/TMI.2023.3342156},
  note = {doi: \href{https://doi.org/10.1109/TMI.2023.3342156}{\nolinkurl{10.1109/TMI.2023.3342156}}}
}

@inproceedings{ref12,
  author = {Perez, Ethan and Strub, Florian and de Vries, Harm and Dumoulin, Vincent and Courville, Aaron},
  title = {{FiLM}: Visual reasoning with a general conditioning layer},
  booktitle = {Proc. AAAI Conf. Artif. Intell.},
  volume = {32},
  number = {1},
  pages = {3942--3951},
  year = {2018},
  doi = {10.1609/aaai.v32i1.11671},
  note = {doi: \href{https://doi.org/10.1609/aaai.v32i1.11671}{\nolinkurl{10.1609/aaai.v32i1.11671}}}
}

@article{ref13,
  author = {Uecker, Martin and Lai, Peng and Murphy, Mark J. and Virtue, Patrick and Elad, Michael and Pauly, John M. and Vasanawala, Shreyas S. and Lustig, Michael},
  title = {{ESPIRiT}---An eigenvalue approach to autocalibrating parallel {MRI}: Where {SENSE} meets {GRAPPA}},
  journal = {Magn. Reson. Med.},
  year = {2014},
  volume = {71},
  number = {3},
  pages = {990--1001},
  month = mar,
  doi = {10.1002/mrm.24751},
  note = {doi: \href{https://doi.org/10.1002/mrm.24751}{\nolinkurl{10.1002/mrm.24751}}}

}

@article{ref14,
  author = {Kim, Tae Hyung and Setsompop, Kawin and Haldar, Justin P.},
  title = {{LORAKS} makes better {SENSE}: Phase-constrained partial {Fourier} {SENSE} reconstruction without phase calibration},
  journal = {Magn. Reson. Med.},
  year = {2017},
  volume = {77},
  number = {3},
  pages = {1021--1035},
  month = mar,
  doi = {10.1002/mrm.26182},
  note = {doi: \href{https://doi.org/10.1002/mrm.26182}{\nolinkurl{10.1002/mrm.26182}}}

}

@inproceedings{ref15,
  author = {Lehtinen, Jaakko and Munkberg, Jacob and Hasselgren, Jon and Laine, Samuli and Karras, Tero and Aittala, Miika and Aila, Timo},
  title = {{Noise2Noise}: Learning image restoration without clean data},
  booktitle = {Proc. 35th Int. Conf. Mach. Learn. (ICML)},
  series = {Proc. Mach. Learn. Res.},
  year = {2018},
  volume = {80},
  pages = {2965--2974},
  publisher = {PMLR},
  url = {https://proceedings.mlr.press/v80/lehtinen18a.html}
}

@inproceedings{ref16,
  author = {Krull, Alexander and Buchholz, Tim-Oliver and Jug, Florian},
  title = {{Noise2Void}---Learning denoising from single noisy images},
  booktitle = {Proc. {IEEE/CVF} Conf. Comput. Vis. Pattern Recognit. (CVPR)},
  year = {2019},
  pages = {2124--2132},
  doi = {10.1109/CVPR.2019.00223},
  note = {doi: \href{https://doi.org/10.1109/CVPR.2019.00223}{\nolinkurl{10.1109/CVPR.2019.00223}}}

}

@inproceedings{ref17,
  author = {Sitzmann, Vincent and Martel, Julien and Bergman, Alexander and Lindell, David and Wetzstein, Gordon},
  title = {Implicit neural representations with periodic activation functions},
  booktitle = {Adv. Neural Inf. Process. Syst.},
  year = {2020},
  volume = {33},
  pages = {7462--7473},
  publisher = {Curran Associates, Inc.},
  url = {https://proceedings.neurips.cc/paper_files/paper/2020/hash/53c04118df112c13a8c34b38343b9c10-Abstract.html}
}

@inproceedings{ref18,
  author = {Tancik, Matthew and Srinivasan, Pratul P. and Mildenhall, Ben and Fridovich-Keil, Sara and Raghavan, Nithin and Singhal, Utkarsh and Ramamoorthi, Ravi and Barron, Jonathan T. and Ng, Ren},
  title = {{Fourier} features let networks learn high frequency functions in low dimensional domains},
  booktitle = {Adv. Neural Inf. Process. Syst.},
  year = {2020},
  volume = {33},
  pages = {7537--7547},
  publisher = {Curran Associates, Inc.},
  url = {https://proceedings.neurips.cc/paper/2020/hash/55053683268957697aa39fba6f231c68-Abstract.html}
}

@article{ref19,
  author = {M{\"u}ller, Thomas and Evans, Alex and Schied, Christoph and Keller, Alexander},
  title = {Instant neural graphics primitives with a multiresolution hash encoding},
  journal = {ACM Trans. Graph.},
  year = {2022},
  volume = {41},
  number = {4},
  pages = {102:1--102:15},
  month = jul,
  doi = {10.1145/3528223.3530127},
  note = {doi: \href{https://doi.org/10.1145/3528223.3530127}{\nolinkurl{10.1145/3528223.3530127}}}

}

@inproceedings{ref20,
  author = {Liu, Rosanne and Lehman, Joel and Molino, Piero and Petroski Such, Felipe and Frank, Eric and Sergeev, Alex and Yosinski, Jason},
  title = {An intriguing failing of convolutional neural networks and the {CoordConv} solution},
  booktitle = {Adv. Neural Inf. Process. Syst.},
  year = {2018},
  volume = {31},
  
  publisher = {Curran Associates, Inc.},
  url = {https://proceedings.neurips.cc/paper_files/paper/2018/hash/60106888f8977b71e1f15db7bc9a88d1-Abstract.html}
}

@inproceedings{ref21,
  author = {Park, Taesung and Liu, Ming-Yu and Wang, Ting-Chun and Zhu, Jun-Yan},
  title = {Semantic image synthesis with spatially-adaptive normalization},
  booktitle = {Proc. {IEEE/CVF} Conf. Comput. Vis. Pattern Recognit. (CVPR)},
  year = {2019},
  pages = {2332--2341},
  doi = {10.1109/CVPR.2019.00244},
  note = {doi: \href{https://doi.org/10.1109/CVPR.2019.00244}{\nolinkurl{10.1109/CVPR.2019.00244}}}

}

@inproceedings{ref22,
  author = {Howard, Sunny and Norreys, Peter and D{\"o}pp, Andreas},
  title = {{CoordGate}: Efficiently computing spatially-varying convolutions in convolutional neural networks},
  booktitle = {Proc. 34th Brit. Mach. Vis. Conf. (BMVC)},
  year = {2023},
  publisher = {BMVA},
  note = {Paper 0744},
  url = {https://ora.ox.ac.uk/objects/uuid:5c4b2496-76e8-4f7c-8a9d-a4d95273544c}
}

@article{ref23,
  author = {Knoll, Florian and Zbontar, Jure and Sriram, Anuroop and Muckley, Matthew J. and Bruno, Mary and Defazio, Aaron and Parente, Marc and Geras, Krzysztof J. and Katsnelson, Joe and Chandarana, Hersh and Zhang, Zizhao and Drozdzalv, Michal and Romero, Adriana and Rabbat, Michael and Vincent, Pascal and Pinkerton, James and Wang, Duo and Yakubova, Nafissa and Owens, Erich and Zitnick, C. Lawrence and Recht, Michael P. and Sodickson, Daniel K. and Lui, Yvonne W.},
  title = {{fastMRI}: A publicly available raw {k}-space and {DICOM} dataset of knee images for accelerated {MR} image reconstruction using machine learning},
  journal = {Radiol. Artif. Intell.},
  year = {2020},
  volume = {2},
  number = {1},
  
  month = jan,
  doi = {10.1148/ryai.2020190007},
  note = {{Art. no. e190007}, doi: \href{https://doi.org/10.1148/ryai.2020190007}{\nolinkurl{10.1148/ryai.2020190007}}}

}

@article{ref24,
  author = {Mugler, III, John P. and Brookeman, James R.},
  title = {Three-dimensional magnetization-prepared rapid gradient-echo imaging ({3D MP RAGE})},
  journal = {Magn. Reson. Med.},
  year = {1990},
  volume = {15},
  number = {1},
  pages = {152--157},
  month = jul,
  doi = {10.1002/mrm.1910150117},
  note = {doi: \href{https://doi.org/10.1002/mrm.1910150117}{\nolinkurl{10.1002/mrm.1910150117}}}

}

@article{ref25,
  author = {Zhang, Tao and Pauly, John M. and Vasanawala, Shreyas S. and Lustig, Michael},
  title = {Coil compression for accelerated imaging with {Cartesian} sampling},
  journal = {Magn. Reson. Med.},
  year = {2013},
  volume = {69},
  number = {2},
  pages = {571--582},
  month = feb,
  doi = {10.1002/mrm.24267},
  note = {doi: \href{https://doi.org/10.1002/mrm.24267}{\nolinkurl{10.1002/mrm.24267}}}
}

@article{ref26,
  author = {Breuer, Felix A. and Blaimer, Martin and Mueller, Matthias F. and Seiberlich, Nicole and Heidemann, Robin M. and Griswold, Mark A. and Jakob, Peter M.},
  title = {Controlled aliasing in volumetric parallel imaging ({2D CAIPIRINHA})},
  journal = {Magn. Reson. Med.},
  year = {2006},
  volume = {55},
  number = {3},
  pages = {549--556},
  month = mar,
  doi = {10.1002/mrm.20787},
  note = {doi: \href{https://doi.org/10.1002/mrm.20787}{\nolinkurl{10.1002/mrm.20787}}}
}

@inproceedings{ref27,
  author = {Kingma, Diederik P. and Ba, Jimmy},
  title = {{Adam}: A method for stochastic optimization},
  booktitle = {Proc. Int. Conf. Learn. Represent. (ICLR)},
  year = {2015},
  url = {https://iclr.cc/archive/www/doku.php%3Fid=iclr2015:accepted-main.html}
}

@article{ref28,
  author = {Wang, Zhou and Bovik, Alan Conrad and Sheikh, Hamid Rahim and Simoncelli, Eero P.},
  title = {Image quality assessment: From error visibility to structural similarity},
  journal = {IEEE Trans. Image Process.},
  year = {2004},
  volume = {13},
  number = {4},
  pages = {600--612},
  month = apr,
  doi = {10.1109/TIP.2003.819861},
  note = {doi: \href{https://doi.org/10.1109/TIP.2003.819861}{\nolinkurl{10.1109/TIP.2003.819861}}}
}

@article{ref29,
  author = {Ravishankar, Saiprasad and Bresler, Yoram},
  title = {{MR} image reconstruction from highly undersampled k-space data by dictionary learning},
  journal = {IEEE Trans. Med. Imag.},
  year = {2011},
  volume = {30},
  number = {5},
  pages = {1028--1041},
  month = may,
  doi = {10.1109/TMI.2010.2090538},
  note = {doi: \href{https://doi.org/10.1109/TMI.2010.2090538}{\nolinkurl{10.1109/TMI.2010.2090538}}}
}

@article{ref30,
  author = {Xue, Wufeng and Zhang, Lei and Mou, Xuanqin and Bovik, Alan C.},
  title = {Gradient magnitude similarity deviation: A highly efficient perceptual image quality index},
  journal = {IEEE Trans. Image Process.},
  year = {2014},
  volume = {23},
  number = {2},
  pages = {684--695},
  month = feb,
  doi = {10.1109/TIP.2013.2293423},
  note = {doi: \href{https://doi.org/10.1109/TIP.2013.2293423}{\nolinkurl{10.1109/TIP.2013.2293423}}}
}

@inproceedings{ref31,
  author = {Zhang, Richard and Isola, Phillip and Efros, Alexei A. and Shechtman, Eli and Wang, Oliver},
  title = {The unreasonable effectiveness of deep features as a perceptual metric},
  booktitle = {Proc. {IEEE/CVF} Conf. Comput. Vis. Pattern Recognit. (CVPR)},
  year = {2018},
  pages = {586--595},
  doi = {10.1109/CVPR.2018.00068},
  note = {doi: \href{https://doi.org/10.1109/CVPR.2018.00068}{\nolinkurl{10.1109/CVPR.2018.00068}}}
}

@article{ref32,
  author = {Jenkinson, Mark and Smith, Stephen},
  title = {A global optimisation method for robust affine registration of brain images},
  journal = {Med. Image Anal.},
  volume = {5},
  number = {2},
  pages = {143--156},
  month = jun,
  year = {2001},
  doi = {10.1016/S1361-8415(01)00036-6},
  note = {doi: \href{https://doi.org/10.1016/S1361-8415(01)00036-6}{\nolinkurl{10.1016/S1361-8415(01)00036-6}}}
}

@article{ref33,
  author = {Smith, Stephen M.},
  title = {Fast robust automated brain extraction},
  journal = {Hum. Brain Mapp.},
  volume = {17},
  number = {3},
  pages = {143--155},
  month = nov,
  year = {2002},
  doi = {10.1002/hbm.10062},
  note = {doi: \href{https://doi.org/10.1002/hbm.10062}{\nolinkurl{10.1002/hbm.10062}}}
}

@article{ref34,
  author = {Basser, Peter J. and Mattiello, James and LeBihan, Denis},
  title = {{MR} diffusion tensor spectroscopy and imaging},
  journal = {Biophys. J.},
  volume = {66},
  number = {1},
  pages = {259--267},
  month = jan,
  year = {1994},
  doi = {10.1016/S0006-3495(94)80775-1},
  note = {doi: \href{https://doi.org/10.1016/S0006-3495(94)80775-1}{\nolinkurl{10.1016/S0006-3495(94)80775-1}}}
}

@article{ref35,
  author = {Behrens, T. E. J. and {Johansen Berg}, H. and Jbabdi, S. and Rushworth, M. F. S. and Woolrich, M. W.},
  title = {Probabilistic diffusion tractography with multiple fibre orientations: What can we gain?},
  journal = {NeuroImage},
  volume = {34},
  number = {1},
  pages = {144--155},
  month = jan,
  year = {2007},
  doi = {10.1016/j.neuroimage.2006.09.018},
  note = {doi: \href{https://doi.org/10.1016/j.neuroimage.2006.09.018}{\nolinkurl{10.1016/j.neuroimage.2006.09.018}}}
}
\end{document}


\raggedbottom
\setlength{\intextsep}{6pt}
\setlength{\textfloatsep}{8pt}
\setlength{\floatsep}{6pt}
\title{Supplementary Material}
\IEEEaftertitletext{\vspace{-5\baselineskip}}
\maketitle
\begin{figure}[H]
\centering
\includegraphics[width=0.78\textwidth]{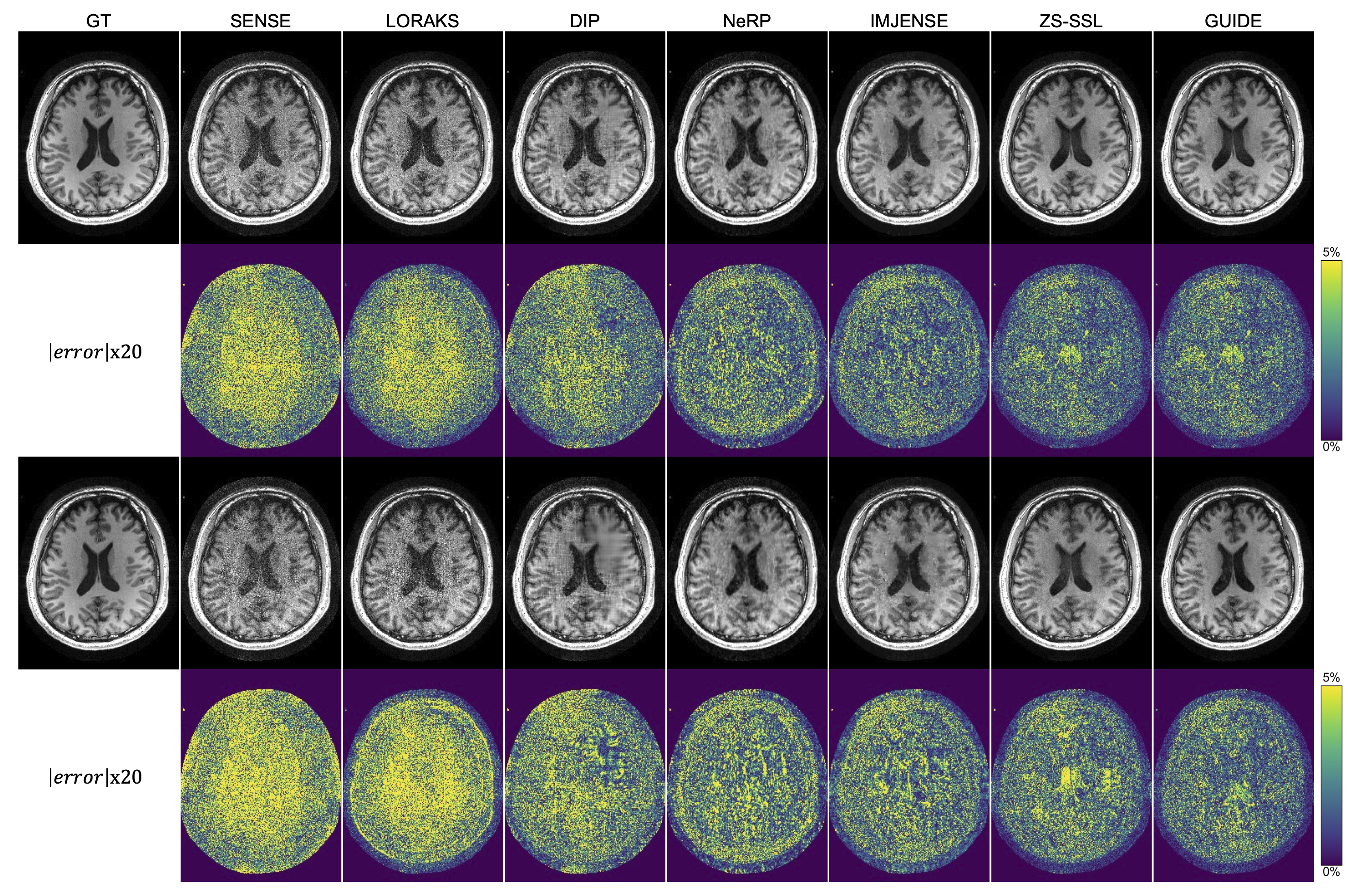}
\caption{MPRAGE reconstructions without the ACS region at \(R = 12\) (a) and \(R = 16\) (b). Columns show the reference (GT), SENSE, LORAKS, DIP, NeRP, IMJENSE, ZS-SSL, and GUIDE. Within each group, the reconstructed images are followed by the corresponding magnitude error maps
relative to the maximum reference magnitude, multiplied by 20 so that the color scale spans errors of 0 to 5\%.}
\label{fig:supp1}
\end{figure}
\begin{table}[H]
\centering
\renewcommand{\arraystretch}{0.95}
\caption{Model comparison for MPRAGE reconstruction without ACS. Best values at each acceleration factor are bold.}
\label{tab:supp1}
\begin{tabular*}{\textwidth}{@{\extracolsep{\fill}}llrrrrrrr@{}}
\toprule 
& & \textbf{SENSE} & \textbf{LORAKS} & \textbf{DIP} & \textbf{NeRP} & \textbf{IMJENSE} & \textbf{ZS-SSL} & \textbf{GUIDE} \\
\midrule
\multirow{6}{*}{\makecell{MPRAGE\\$R = 12$}} 
& NRMSE$\downarrow$ & 0.1768 & 0.1667 & 0.1826 & 0.1326 & 0.1079 & 0.0965 & \textbf{0.0908} \\ 
& PSNR (dB)$\uparrow$ & 37.73 & 38.24 & 37.44 & 40.23 & 42.02 & 42.99 & \textbf{43.52} \\ 
& SSIM$\uparrow$ & 0.8810 & 0.9056 & 0.8973 & 0.9380 & 0.9542 & \textbf{0.9589} & 0.9573 \\ 
& HFEN$\downarrow$ & 0.2837 & 0.2733 & 0.3179 & 0.2861 & 0.2228 & 0.1815 & \textbf{0.1730} \\ 
& LPIPS$\downarrow$ & 0.1429 & 0.1353 & 0.1352 & 0.0795 & 0.0732 & 0.0384 & \textbf{0.0342} \\ 
& GMSD$\downarrow$ & 0.0877 & 0.0826 & 0.0915 & 0.0825 & 0.0606 & 0.0479 & \textbf{0.0423} \\
\midrule
\multirow{6}{*}{\makecell{MPRAGE\\$R = 16$}} 
& NRMSE$\downarrow$ & 0.2156 & 0.2124 & 0.2089 & 0.1450 & 0.1246 & 0.1133 & \textbf{0.1047} \\ 
& PSNR (dB)$\uparrow$ & 36.00 & 36.13 & 36.28 & 39.45 & 40.77 & 41.59 & \textbf{42.28} \\ 
& SSIM$\uparrow$ & 0.8475 & 0.8756 & 0.8784 & 0.9344 & 0.9435 & 0.9496 & \textbf{0.9500} \\ 
& HFEN$\downarrow$ & 0.3363 & 0.3378 & 0.3708 & 0.3236 & 0.2605 & 0.2115 & \textbf{0.1998} \\ 
& LPIPS$\downarrow$ & 0.1916 & 0.1886 & 0.1605 & 0.1109 & 0.0910 & 0.0500 & \textbf{0.0431} \\ 
& GMSD$\downarrow$ & 0.1102 & 0.1088 & 0.1106 & 0.1009 & 0.0761 & 0.0616 & \textbf{0.0536} \\
\bottomrule
\end{tabular*}
\end{table}
\begin{table}[H]
\centering
\renewcommand{\arraystretch}{0.95}
\caption{Conditioning ablation for MPRAGE reconstruction without ACS. Best values at each acceleration factor are bold.}
\label{tab:supp2}
\begin{tabularx}{\textwidth}{@{}ll*{4}{>{\centering\arraybackslash}X}@{}}
\toprule 
& & \textbf{Base} & \textbf{Iteration} & \textbf{Coordinate} & \makecell{\textbf{Iteration +}\\\textbf{Coordinate}} \\
\midrule
\multirow{6}{*}{\makecell{MPRAGE\\$R = 12$}} 
& NRMSE$\downarrow$ & 0.0965 & 0.0923 & 0.0935 & \textbf{0.0908} \\ 
& PSNR (dB)$\uparrow$ & 42.99 & 43.37 & 43.26 & \textbf{43.52} \\ 
& SSIM$\uparrow$ & \textbf{0.9589} & 0.9585 & 0.9575 & 0.9573 \\ 
& HFEN$\downarrow$ & 0.1815 & 0.1757 & 0.1767 & \textbf{0.1730} \\ 
& LPIPS$\downarrow$ & 0.0384 & 0.0346 & 0.0359 & \textbf{0.0342} \\ 
& GMSD$\downarrow$ & 0.0479 & 0.0447 & 0.0437 & \textbf{0.0423} \\
\midrule
\multirow{6}{*}{\makecell{MPRAGE\\$R = 16$}} 
& NRMSE$\downarrow$ & 0.1133 & 0.1069 & 0.1079 & \textbf{0.1047} \\ 
& PSNR (dB)$\uparrow$ & 41.59 & 42.10 & 42.02 & \textbf{42.28} \\ 
& SSIM$\uparrow$ & 0.9496 & 0.9493 & \textbf{0.9506} & 0.9500 \\ 
& HFEN$\downarrow$ & 0.2115 & 0.2031 & 0.2025 & \textbf{0.1998} \\ 
& LPIPS$\downarrow$ & 0.0500 & 0.0448 & 0.0433 & \textbf{0.0431} \\ 
& GMSD$\downarrow$ & 0.0616 & 0.0576 & 0.0547 & \textbf{0.0536} \\
\bottomrule
\end{tabularx}
\end{table}